\documentclass[aps,prd,reprint,amsmath,amssymb,nofootinbib,longbibliography,floatfix,superscriptaddress]{revtex4-2}
\usepackage[T1]{fontenc}
\usepackage{placeins}
\usepackage{needspace}
\usepackage{amsmath}
\allowdisplaybreaks[4]
\usepackage{lmodern}
\usepackage{graphicx}
\usepackage{bm}
\usepackage{booktabs}
\usepackage{hyperref}
\hypersetup{colorlinks=true,citecolor=blue,linkcolor=blue,urlcolor=blue}
\newcommand{\MM}{\mathcal M}
\newcommand{\eh}{\hat\eta}
\newcommand{\dd}{\mathrm d}
\newcommand{\ms}{\mathrm{ms}}
\newcommand{\ph}{\mathrm{ph}}

\makeatletter
\AtBeginDocument{\immediate\write\@auxout{\string\citation{PRDControl}}}
\makeatother
\begin{document}
\title{Periodic orbit waveforms and axial ringdown of a nonsingular hairy Bardeen black hole}

\author{Yi Yang}
\email{yiyang@mail.gufe.edu.cn}
\affiliation{School of Mathematics and Statistics, Guizhou University of Finance and Economics, Guiyang, 550025, China}
\affiliation{School of Big Data Statistics, Guizhou University of Finance and Economics, Guiyang 550025, China}

\author{Ali \"Ovg\"un}
\email{ali.ovgun@emu.edu.tr}
\affiliation{ Physics Department, Eastern Mediterranean University, Famagusta, 99628 North Cyprus via Mersin 10, Turkiye.}

\author{Gaetano Lambiase}
\email{lambiase@sa.infn.it}
\affiliation{Dipartimento di Fisica ``E.R Caianiello'', Universit\'a degli Studi di Salerno, Via Giovanni Paolo II, 132 - 84084 Fisciano (SA), Italy}
\affiliation{Istituto Nazionale di Fisica Nucleare - Gruppo Collegato di Salerno , Via Giovanni Paolo II, 132 - 84084 Fisciano (SA), Italy}

\author{Dong Liu}
\email{dongliu@gzmu.edu.cn(Corresponding author)}
\affiliation{Department of Physics, Guizhou Minzu University, Guiyang, 550025, China}

\author{Zheng-Wen Long}
\email{zwlong@gzu.edu.cn}
\affiliation{College of Physics, Guizhou University, Guiyang, 550025, China}

\date{\today}

\begin{abstract}
We investigate conservative periodic motion, quadrupole gravitational-wave spectra, and axial quasinormal modes of the nonsingular hairy Bardeen spacetime. The asymptotic mass is $\mathcal M=M+\beta\gamma/2$. Orbital and optical comparisons hold $\mathcal M$ fixed, while the quasinormal-mode tables retain the seed-mass convention $M=1$ and are related by an explicit mass conversion. With $g=Q/\mathcal M$, $s=\beta\gamma/(2\mathcal M)$, and $\hat\eta=\eta/\mathcal M^2$, the configuration $(g,s,\hat\eta)=(0.45,0.25,29)$ supports two disconnected bands of radially stable circular motion and three bound periodic orbits sharing $e=0.05$ and $q=\Omega_\phi/\Omega_r-1=6$. Their distinct radial periods and coordinate-time quadrupole spectra resolve the orbital branches. The same geometry has shadow deviation $\delta=-0.13818$, consistent with both selected calibrated Sgr~A* intervals for an independent minimally coupled Maxwell sector. Axial modes are computed with a Chebyshev pseudospectral method under a specified anisotropic-source response and complemented by characteristic time evolution. Positivity of the axial potential establishes mode stability for radiative multipoles. In the sampled seed-mass scans, increasing charge raises the oscillation frequency and reduces the damping rate, whereas the hair produces nonmonotonic damping. We also establish the exact $\beta\gamma$ degeneracy, the leading screened combination $(1-s)g^2$, and the quadrupole repetition rule for even-leaf orbits. Together these results relate the exterior matter distribution to orbital multiplicity, null capture, and axial ringing within a common geometric framework.
\end{abstract}

\maketitle

\section{Introduction}
\label{sec:introduction}

Gravitational-wave observations and horizon-scale imaging have established complementary ways to investigate the strong gravitational fields of black holes \cite{Abbott2016,Akiyama2019}. Orbital motion measures the radial structure of the exterior gravitational field through precession and fundamental frequencies. The capture boundary of light probes the null potential, while quasinormal ringing describes the response of a perturbed black hole and its supporting source. A useful theoretical comparison therefore follows these quantities through a common family of spacetimes, with the mass scale and the dynamics of each sector specified consistently. For geometries containing matter outside the horizon, this approach also reveals which features follow directly from the background and which encode its response to disturbances.

Regular black-hole models provide a concrete setting for this investigation. The Bardeen geometry replaces the central curvature singularity with a de Sitter core and admits an interpretation in terms of a nonlinear magnetic monopole \cite{Bardeen1968,AyonBeato2000}. Gravitational decoupling extends such constructions by adding a controlled source sector to a chosen seed \cite{Ovalle2021}. Misyura, Rinc\'on, and Vertogradov used this method to construct the nonsingular hairy Bardeen solution considered here \cite{Misyura2024}. Its additional anisotropic source has characteristic radius $(\beta\gamma\eta)^{1/3}$. Varying this scale redistributes matter across the region occupied by photon spheres and bound trajectories, providing a direct mechanism for changes in exterior dynamics.

The orbital analysis builds on the rational classification of periodic black-hole geodesics introduced by Levin and Perez-Giz \cite{LevinPerezGiz2008}. 
Wei et al. applied this classification to the periodic orbits of massive test particles around a Kehagias-Sfetsos black hole~\cite{Wei:2019zdf}.
Bound periodic motion has been studied in the Bardeen geometry and in other hairy spacetimes \cite{GaoDeng2020,LinDeng2023}; recent work also examines approximate gravitational radiation from periodic trajectories in regular hairy and pure-Bardeen backgrounds \cite{Meng2025,Huang2026Bardeen}. For the present metric, circular motion, epicyclic frequencies, and circular photon orbits have already been investigated \cite{Mustafa2025,Benkrane2025}. Multiple stable circular regions also occur in other regular geometries \cite{Berry2021}. We develop this foundation by following all resolved physical orbital branches and testing whether the resulting structure remains compatible with calibrated shadow sizes.

The central orbital result is an exterior bifurcation that produces two disconnected bands of radially stable bound circular motion. In the dimensionless variables $g=Q/\mathcal M$, $s=\beta\gamma/(2\mathcal M)$, and $\hat\eta=\eta/\mathcal M^2$, a representative black hole at $(g,s,\hat\eta)=(0.45,0.25,29)$ has three physical marginal-stability radii. At the same geometry, three periodic orbits share eccentricity $e=0.05$ and winding ratio $q=\Omega_\phi/\Omega_r-1=6$. Their energies, angular momenta, and absolute frequencies differ, so a branch designation completes the periodic-orbit label. Exact turning-point quadratures and independent geodesic evolution establish this multiplicity. Coordinate-time quadrupole waveforms then translate the distinct orbital periods into distinct harmonic spectra.

The perturbative analysis supplies a second dynamical description of the same family. Black-hole ringing is governed by the wave operator and radiative boundary conditions established in perturbation theory \cite{ReggeWheeler1957,Vishveshwara1970,Berti2009,KonoplyaZhidenko2011}. Regular and hairy backgrounds have motivated studies of gravitational quasinormal modes and time evolution \cite{Ulhoa2014,Liu2020,Zhao2024,Yang2023,Yang:2026pvb}. Zhao et al. studied how radial pressure in an anisotropic matter distribution surrounding a black hole affects circular geodesics and axial quasinormal modes~\cite{Zhao:2026eti}.
Here the effective anisotropic source is assigned a definite axial response: its covariant angular matter variables are held fixed, and the metric-induced stress variation is retained. This closure yields a single axial master equation. We evaluate its fundamental modes for angular multipoles $\ell=2,3,4$ using Chebyshev--Lobatto collocation \cite{Jansen2017} and evolve Gaussian initial data with a double-null characteristic scheme \cite{Gundlach1994}. The two calculations describe oscillation, damping, and the subsequent wave response within the adopted source model.

The connection between these sectors requires an explicit mass convention. The coefficient of the asymptotic $1/r$ term gives $\mathcal M=M+\beta\gamma/2$. Our orbital and optical comparisons hold this ADM mass fixed. The quasinormal-mode tables retain $M=1$, and changing $\beta$ at fixed $\gamma$ consequently changes both the source profile and the ADM mass. A tabulated dimensionless frequency $M\omega$ is converted by $\mathcal M\omega=(\mathcal M/M)(M\omega)$, with charge and distribution scale expressed as $Q/\mathcal M$ and $\eta/\mathcal M^2$. This conversion places each configuration in the same dimensionless parameter space and makes the interpretation of the different scan directions explicit.

For the optical comparison, observed light is assigned to an independent minimally coupled Maxwell sector. The corresponding capture shadow can then be compared with the calibrated Sgr~A* shadow-deviation intervals published by the Event Horizon Telescope Collaboration \cite{EHTSgrAVI2022}. This photon prescription is physically relevant because disturbances of the nonlinear electromagnetic field supporting a Bardeen seed can instead follow an effective optical geometry \cite{StuchlikSchee2019}. The multiband example has $\delta=-0.13818$ and satisfies both selected Sgr~A* interval checks. We also identify the exact dependence on $\beta\gamma$ and the leading screened dependence on $(1-s)g^2$. Together, the branch analysis, optical consistency sets, and axial spectra show how the radial extent of the additional matter shapes the dynamical information carried by this black-hole family.

An analytic positivity argument establishes mode stability of the axial operator. Its large-multipole limit also connects the oscillation frequency to the capture impact parameter and the damping rate to the photon-orbit Lyapunov exponent. Independent spectral calculations at $\ell=10,20,40$ verify this connection at the same multiband benchmark.

The paper is organized as follows. Section~\ref{sec:hairy_bardeen_background} introduces the geometry and mass convention. Section~\ref{sec:hairy_bardeen_gw} presents the periodic-orbit waveforms. Section~\ref{sec:axial} derives the axial equation and its stability and eikonal properties. Section~\ref{sec:qnm_results} reports the spectrum and time-domain evolution. Sections~\ref{sec:discussion} and \ref{sec:conclusions} discuss the combined results and conclusions.

\section{Geometry and mass normalization}
\label{sec:hairy_bardeen_background}
We consider the static, spherically symmetric solution constructed by Misyura, Rinc\'on, and Vertogradov through gravitational decoupling \cite{Misyura2024},
\begin{equation}
 \dd s^2=-f(r)\dd t^2+\frac{\dd r^2}{f(r)}+r^2\dd\Omega^2,
 \label{eq:metric}
\end{equation}
with
\begin{equation}
 f(r)=1-\frac{2Mr^2}{(Q^2+r^2)^{3/2}}
 -\frac{a}{r}\left(1-e^{-r^3/(a\eta)}\right),
 \qquad a=\beta\gamma.
 \label{eq:HB_lapse_gw}
\end{equation}
The signature is $(-,+,+,+)$, and $G=c=1$ unless physical units are restored explicitly. Here $M>0$ is the Bardeen seed mass and $Q\geq0$ is the magnitude of the magnetic charge. Relative to Ref.~\cite{Misyura2024}, the parameters are identified as $E=Q$, $\alpha=\beta$, $L=\gamma$, and $\lambda^2=\eta$. Thus $\beta$ is dimensionless, $\gamma$ has dimensions of length, and $\eta$ has dimensions of length squared. The regular hairy branch has $Q>0$, $a>0$, and $\eta>0$.

Writing $f=1-2m(r)/r$ gives the enclosed mass
\begin{equation}
 m(r)=\frac{Mr^3}{(r^2+Q^2)^{3/2}}
 +\frac a2\left(1-e^{-r^3/(a\eta)}\right).
 \label{eq:HB_mass_review}
\end{equation}
The large-radius expansion is
\begin{align}
 f(r)={}&1-\frac{2\MM}{r}+\frac{3MQ^2}{r^3}
 -\frac{15MQ^4}{4r^5}+O(r^{-7})
 \nonumber\\
 &+\frac a r e^{-r^3/(a\eta)},\qquad
 \MM=M+\frac a2.
 \label{eq:ADM}
\end{align}
The asymptotic normalization $f(\infty)=1$ fixes the time coordinate, and $\MM$ is the ADM mass measured by distant dynamics. We separate this overall scale from the geometry through
\begin{equation}
 x=\frac r\MM,\qquad g=\frac Q\MM,\qquad
 s=\frac a{2\MM},\qquad \eh=\frac\eta{\MM^2}.
 \label{eq:parameters}
\end{equation}
Since $M=(1-s)\MM$, the metric function $F(x)\equiv f(\MM x)$ takes the form
\begin{equation}
 F(x)=1-\frac{2(1-s)x^2}{(x^2+g^2)^{3/2}}
 -\frac{2s}{x}\left(1-e^{-u}\right),\qquad
 u=\frac{x^3}{2s\eh}.
 \label{eq:F}
\end{equation}
The characteristic radius of the additional source is
\begin{equation}
 x_h=(2s\eh)^{1/3}.
 \label{eq:hairscale}
\end{equation}
The domain $g>0$, $0<s<1$, and $\eh>0$ describes the regular positive-seed family. We evaluate the hairless Bardeen boundary separately, and use $g=s=0$ as the Schwarzschild reference.

Einstein's equations define an effective anisotropic source $T^\mu{}_\nu=\operatorname{diag}(-\rho,p_r,p_t,p_t)$:
\begin{align}
 \rho(r)&=\frac{m'(r)}{4\pi r^2}
 =\frac{3MQ^2}{4\pi(r^2+Q^2)^{5/2}}
 +\frac{3e^{-r^3/(a\eta)}}{8\pi\eta},
 \label{eq:HB_density_review}\\
 p_r&=-\rho,\qquad
 p_t=-\frac{m''}{8\pi r}=-\rho-\frac r2\rho'.
 \label{eq:HB_pressures_review}
\end{align}
Primes on functions of $r$ denote $r$ derivatives; primes on $F(x)$ below denote $x$ derivatives. The mass profile is nonnegative, nondecreasing, and bounded above by $\MM$. Furthermore, $\rho\geq0$ and $\rho+p_t=-r\rho'/2\geq0$, so the weak energy condition holds in the positive-parameter domain.

For fixed positive $g,s,\eh$, the central expansion is
\begin{align}
 F(x)&=1-C_0x^2+\frac{3(1-s)}{g^5}x^4
 +\frac{x^5}{4s\eh^2}+O(x^6),\nonumber\\
 C_0&=\frac{2(1-s)}{g^3}+\frac1\eh.
 \label{eq:core}
\end{align}
The de Sitter core has $\Lambda_{\rm core}=3C_0/\MM^2$ and finite curvature:
\begin{gather}
 \MM^2R\to12C_0,\qquad \MM^4K\to24C_0^2,\nonumber\\
 \MM^4R_{\mu\nu}R^{\mu\nu}\to36C_0^2.
 \label{eq:invariants}
\end{gather}
The limit $a\to0^+$ at fixed $r>0$ yields the Bardeen exterior. Its central limit is nonuniform because the added density retains a finite central value as its characteristic radius shrinks. At $Q=0$ with $M>0$, the seed term restores a singular center; the corresponding configurations are useful exterior reference limits in the charge scan.

Black holes are selected by the existence of an outer positive root $r_h$ of $f(r_h)=0$. A degenerate horizon also satisfies $f'(r_h)=0$. The orbital calculations retain exterior turning points and all physical circular branches, while the shadow maps mask horizonless configurations.

The orbital and optical comparisons in Sec.~\ref{sec:hairy_bardeen_gw} hold $\MM$ fixed. The QNM tables in Sec.~\ref{sec:qnm_results} preserve the seed-mass convention $M=1$. For $\gamma=1$ in those scans,
\begin{gather}
 \MM=1+\frac\beta2,\qquad g=\frac Q{1+\beta/2},\nonumber\\
 s=\frac\beta{2+\beta},\qquad \eh=\frac\eta{(1+\beta/2)^2}.
 \label{eq:qnm_parameter_conversion}
\end{gather}
A tabulated frequency $M\omega$ is converted to ADM units by
\begin{equation}
 \MM\omega=\frac\MM M(M\omega).
 \label{eq:qnm_mass_conversion}
\end{equation}
This relation connects the two scan conventions and isolates the change in scale that accompanies a variation of the hair at fixed seed mass.

\section{Periodic orbits, gravitational waveforms, and shadow constraints}
\label{sec:hairy_bardeen_gw}

\subsection{Timelike dynamics and circular stability}
\label{sec:timelike}
We use $G=c=\MM=1$ throughout this section, with $x=r/\MM$ and both coordinate and proper times measured in units of $\MM$. Primes denote derivatives with respect to $x$. The lapse $F(x)$ and dimensionless parameters are defined in Eqs.~\eqref{eq:F} and \eqref{eq:parameters}. Spherical symmetry permits restriction to $\theta=\pi/2$. A neutral test body has specific energy $E$ and dimensionless specific angular momentum $\mathcal{L}=L/\MM$,
\begin{equation}
E=F\frac{\dd t}{\dd\tau},\qquad
\mathcal{L}=x^2\frac{\dd\phi}{\dd\tau},
\end{equation}
and the normalization of its four-velocity gives
\begin{equation}
\left(\frac{\dd x}{\dd\tau}\right)^2=\mathcal R(x)
=E^2-V_{\mathcal{L}}(x),\qquad
V_{\mathcal{L}}=F\left(1+\frac{\mathcal{L}^2}{x^2}\right).
\label{eq:radial}
\end{equation}
Bound geodesics considered here have $E<1$ and an exterior interval $x_p<x<x_a$ on which $\mathcal R\ge0$, bounded by two turning points. The numerical search enforces these conditions over the complete radial interval as well as at its endpoints.

Circular orbits satisfy $V_{\mathcal{L}}=E^2$ and $V_{\mathcal{L}}'=0$, giving
\begin{equation}
\mathcal{L}_c^2=\frac{x^3F'}{D},\qquad E_c^2=\frac{2F^2}{D},
\qquad D=2F-xF'.
\label{eq:circular}
\end{equation}
Physical timelike circles require $F>0$, $D>0$, and $F'>0$. Their coordinate-time azimuthal and radial epicyclic frequencies are
\begin{align}
\Omega_\phi^2&=\frac{F'}{2x},
\label{eq:Ophi}\\
\Omega_r^2&=\frac12\left(FF''-2F'^2+\frac{3FF'}x\right)
=\frac{\mathcal C(x)}{2x},
\label{eq:Or}\\
\mathcal C(x)&=xFF''-2xF'^2+3FF'.
\label{eq:C}
\end{align}
These follow by linearizing the radial equation at fixed $E$ and $\mathcal{L}$, then converting proper time to the asymptotically normalized coordinate time. The sign of $\Omega_r^2$ diagnoses radial test-particle stability: $\Omega_r^2>0$ gives stable oscillations, while $\Omega_r^2<0$ gives an unstable radial displacement.

\begin{figure*}[t]
\includegraphics[width=\textwidth]{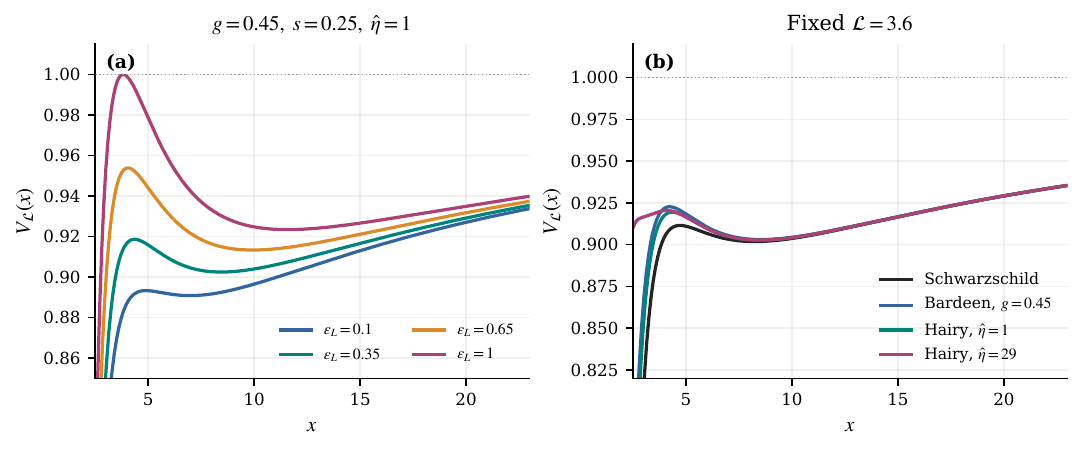}
\caption{Timelike effective potentials. In (a), $\epsilon_L=(\mathcal{L}-\mathcal{L}_{
\rm ISCO})/(\mathcal{L}_{
\rm mb}-\mathcal{L}_{
\rm ISCO})$ measures position within the selected angular-momentum interval. Panel (b) compares the geometries at fixed $\mathcal{L}=3.6$ and fixed ADM mass. The dotted horizontal line is the escape threshold $E^2=1$. }
\label{fig:potential}
\end{figure*}

We retain all resolved physical roots of $\mathcal C=0$ and denote the outermost marginal radius by $x_{
\ms,\rm out}$, the inner boundary of the stable circular sequence connected to infinity. It coincides with the conventional ISCO when there is a single stable branch. A marginally bound circular orbit additionally satisfies $E_c=1$, or
\begin{equation}
xF'=2F(1-F).
\label{eq:mbo}
\end{equation}
The interval $\mathcal{L}_{\rm ISCO}\le\mathcal{L}\le
\mathcal{L}_{\rm mb}$ selects a useful family of strong-field trajectories. The full stable bound domain extends to larger angular momentum. Figure~\ref{fig:potential} shows how varying $\mathcal{L}$ and the source profile changes the timelike potential.

\subsection{An exterior bifurcation and disconnected stable bands}
\label{sec:bands}
A representative configuration is
\begin{equation}
(g,s,\eh)=(0.45,0.25,29).
\label{eq:benchmark}
\end{equation}
It has two horizons, $x_-=0.35162766$ and $x_+=1.36566305$, and a capture photon sphere at $x_{
\ph}=2.12188932$. Three physical marginal stability radii occur outside these surfaces; their constants are given in Table~\ref{tab:ms}. The sign of $\Omega_r^2$ changes outward as $-,+,-,+$. Thus
\begin{equation}
3.02988191<x<3.50549292
\label{eq:innerband}
\end{equation}
is a stable bound circular band, separated by an unstable interval from the stable branch $x>5.74669383$ connected to infinity. The inner band has $E_c^2<1$ throughout the stated interval. The complete set of marginal radii identifies both stable regions and the intervening unstable band.

\begin{table}[t]
\caption{Physical marginally stable circles for Eq.~\eqref{eq:benchmark}. All radii are outside the event horizon and satisfy $F,D,F'>0$. }
\label{tab:ms}
\begin{ruledtabular}
\begin{tabular}{cccc}
 & $x$ & $E_c^2$ & $\mathcal{L}_c^2$\\
\hline
$x_1$ & 3.02988191 & 0.92979190 & 13.27711508\\
$x_2$ & 3.50549292 & 0.93669759 & 13.45413538\\
$x_3$ & 5.74669383 & 0.88485240 & 11.63281740
\end{tabular}
\end{ruledtabular}
\end{table}

\begin{figure*}[t]
\includegraphics[width=\textwidth]{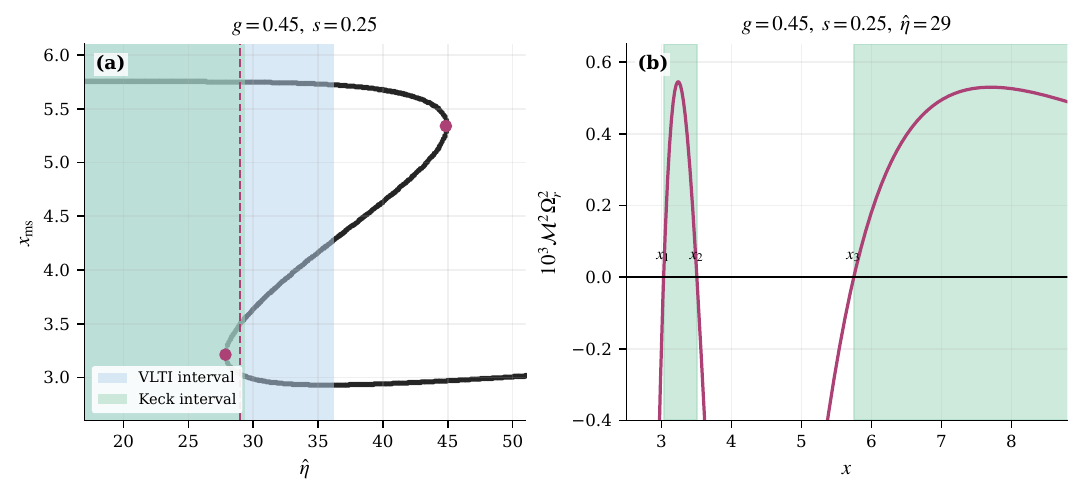}
\caption{Disconnected stable circular bands at $g=0.45,s=0.25$. (a) Physical marginal stability roots as the hair scale changes. Dots mark the two solutions of $\mathcal C=\partial_x\mathcal C=0$. Shaded regions are the separate calibrated-shadow consistency intervals discussed in Sec.~\ref{sec:EHT}. (b) The radial epicyclic frequency at $\eh=29$. Green intervals are stable; the three zeroes are listed in Table~\ref{tab:ms}.}
\label{fig:bifurcation}
\end{figure*}

At fixed $g=0.45$ and $s=0.25$, the pair of inner marginal radii is born at a double root of the stability equation,
\begin{equation}
\mathcal C(x;\eh)=0,\qquad \partial_x\mathcal C(x;\eh)=0.
\label{eq:fold}
\end{equation}
Solving these conditions gives
\begin{align}
(\eh_{\rm birth},x_{\rm birth})&=(27.86087255,3.21260573),\\
(\eh_{\rm merge},x_{\rm merge})&=(44.85475339,5.33875728).
\end{align}
Between these values there are three marginal radii on this slice. At the second fold, the middle and outer roots merge, and the previously separated stable regions join. Figure~\ref{fig:bifurcation} displays the roots and the epicyclic sign changes. Equations~\eqref{eq:fold} locate the transitions more accurately than a finite parameter mesh.

This structure is caused by the exterior mass profile. At the benchmark, the source scale in Eq.~\eqref{eq:hairscale} is $x_h=2.43849948>x_+$. The additional matter extends beyond the horizon, and its radial density gradient modifies the restoring force near the inner stable band. The bifurcation therefore probes the spatial distribution of the exterior source.

\subsection{Periodic geodesics and nonunique orbital labels}
\label{sec:periodic}
\subsubsection{Turning points, frequencies, and regular quadrature}
We parameterize a bound orbit by the actual turning-point eccentricity $e=(x_a-x_p)/(x_a+x_p)$ and the semilatus rectum $p$,
\begin{equation}
x_p=\frac p{1+e},\qquad x_a=\frac p{1-e},\qquad 0<e<1.
\label{eq:pe}
\end{equation}
The constants follow directly from $\mathcal R(x_p)=\mathcal R(x_a)=0$:
\begin{align}
\mathcal{L}^2&=\frac{F_a-F_p}{F_p/x_p^2-F_a/x_a^2},
\label{eq:ellpe}\\
E^2&=F_p\left(1+\frac{\mathcal{L}^2}{x_p^2}\right),
\label{eq:Epe}
\end{align}
where $F_p=F(x_p)$ and $F_a=F(x_a)$. Each candidate is retained when these constants are positive, $E<1$, and the complete turning-point interval is exterior and radially allowed.

The coordinate-time radial period and azimuthal advance are
\begin{align}
T_r&=2\int_{x_p}^{x_a}\frac{E\,\dd x}{F\sqrt{\mathcal R}},
\label{eq:Tr}\\
\Delta\phi&=2\int_{x_p}^{x_a}\frac{\mathcal{L}\,\dd x}{x^2\sqrt{\mathcal R}},
\label{eq:Dphi}\\
\Omega_r&=\frac{2\pi}{T_r},\qquad
\Omega_\phi=\frac{\Delta\phi}{T_r},\qquad
q=\frac{\Delta\phi}{2\pi}-1.
\label{eq:q}
\end{align}
For eccentric orbits the frequencies in Eq.~\eqref{eq:q} are fundamental frequencies, whereas Eqs.~\eqref{eq:Ophi}--\eqref{eq:Or} are their circular limits, reached continuously as the turning points approach one another.

Both integrals have removable endpoint singularities under
\begin{equation}
x(\chi)=\frac p{1+e\cos\chi},\qquad 0\le\chi\le2\pi.
\label{eq:anomaly}
\end{equation}
Then $\dd\tau/\dd\chi=|x_{,\chi}|/\sqrt{\mathcal R}$, $\dd t/\dd\chi=(E/F)\dd\tau/\dd\chi$, and $\dd\phi/\dd\chi=(\mathcal{L}/x^2)\dd\tau/\dd\chi$. Analytic endpoint limits and a local integral of $V_{\mathcal{L}}'$ avoid subtraction of nearly equal numbers. Details are given in Appendix~\ref{app:numerics}.

\begin{figure*}[!t]
\includegraphics[width=0.94\textwidth]{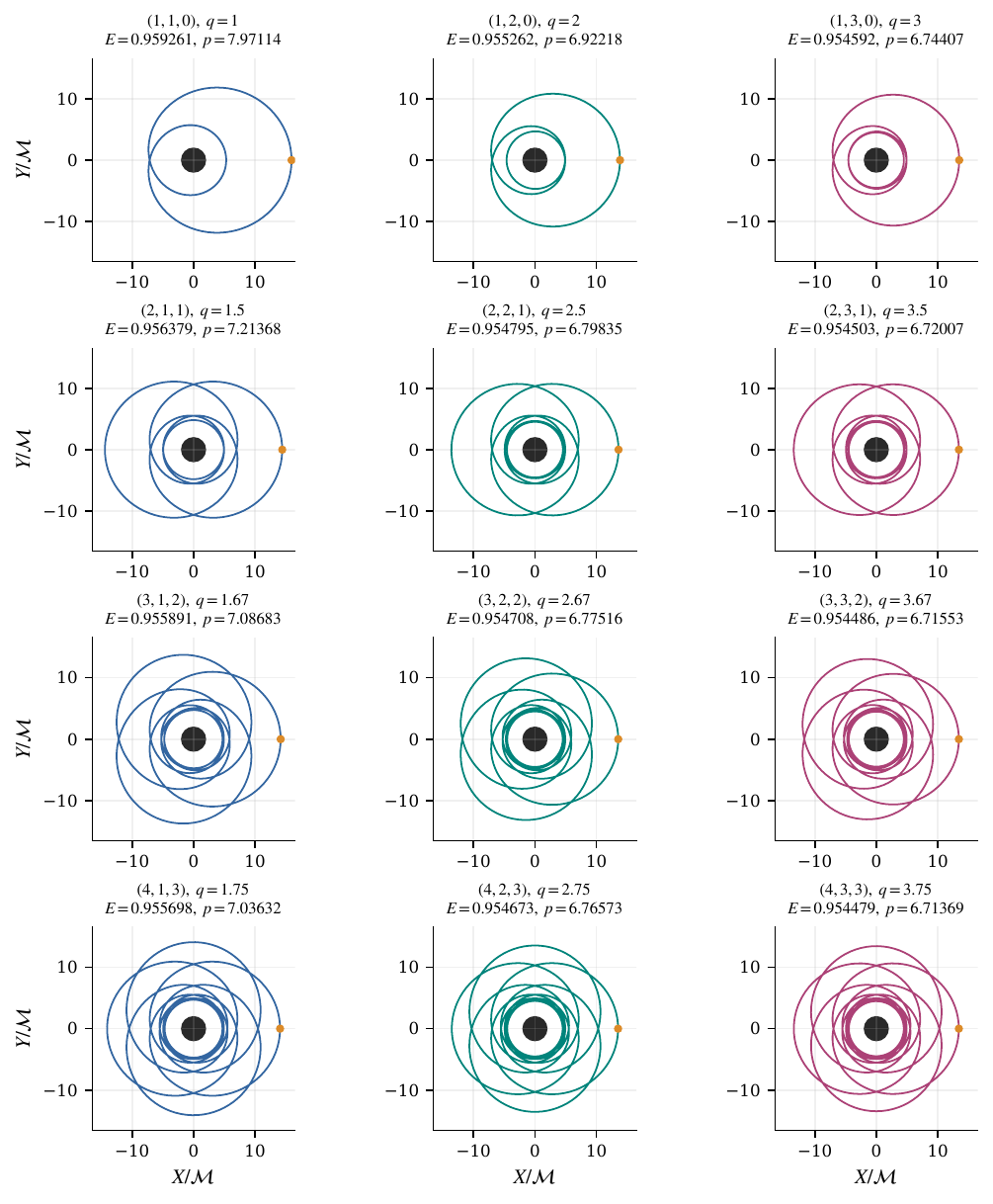}
\caption{Periodic-orbit atlas at $g=0.45,s=0.25,\eh=1,e=0.5$. Rows vary the leaf number $z$, columns vary the whirl integer $w$, and $v=z-1$ except for the integer cases $z=1,v=0$. Each panel integrates a full spatial closure, $zT_r$, beginning at apastron. The dark disk marks the event horizon; the orange point marks the initial position.}
\label{fig:atlas}
\end{figure*}

Closed spatial trajectories occur when the winding ratio is rational \cite{LevinPerezGiz2008}:
\begin{equation}
q=w+\frac vz,\qquad
\Delta\phi=2\pi\frac Nz,\qquad
N=z(1+w)+v.
\label{eq:taxonomy}
\end{equation}
For noninteger $q$, $0<v<z$ and $\gcd(v,z)=1$; integer $q$ uses $z=1,v=0$. The spatial closure time is $zT_r$. Figure~\ref{fig:atlas} provides a twelve-orbit atlas at fixed $e=0.5$. Each panel uses a solved periodicity condition to set its semilatus rectum, energy, and angular momentum.

\subsubsection{Three branches with a common winding ratio and eccentricity}
At fixed $e$, the search includes all resolved admissible intervals in $p$. Periastron and apastron tangencies, $V_{\mathcal{L}}'(x_p)=0$ and $V_{\mathcal{L}}'(x_a)=0$, partition candidate domains. We test $E<1$, exteriority, and $\mathcal R\ge0$ before solving $q(p,e)=q_\star$ on each interval. This construction retains the distinct solutions on folded frequency-ratio branches.

\begin{table*}[!t]
\caption{Three physical $(z,w,v)=(1,6,0)$ orbits at $e=0.05$ in the geometry of Eq.~\eqref{eq:benchmark}. The frequencies are coordinate-time angular frequencies in units $\MM^{-1}$; each branch has its own radial period and absolute frequency scale.}
\label{tab:triple}
\begin{ruledtabular}
\begin{tabular}{lrrrrrr}
Branch & $p$ & $E$ & $\mathcal{L}$ & $T_r$ & $\Omega_r$ & $\Omega_\phi$\\
\hline
Inner 1 & 3.200231663 & 0.965707276 & 3.653086041 & 294.062746939 & 0.021366818 & 0.149567729\\
Inner 2 & 3.310802498 & 0.966731575 & 3.660052733 & 303.709763729 & 0.020688124 & 0.144816869\\
Outer & 5.899219572 & 0.940846060 & 3.413125649 & 629.501495610 & 0.009981208 & 0.069868455
\end{tabular}
\end{ruledtabular}
\end{table*}

\begin{figure*}[t]
\includegraphics[width=\textwidth]{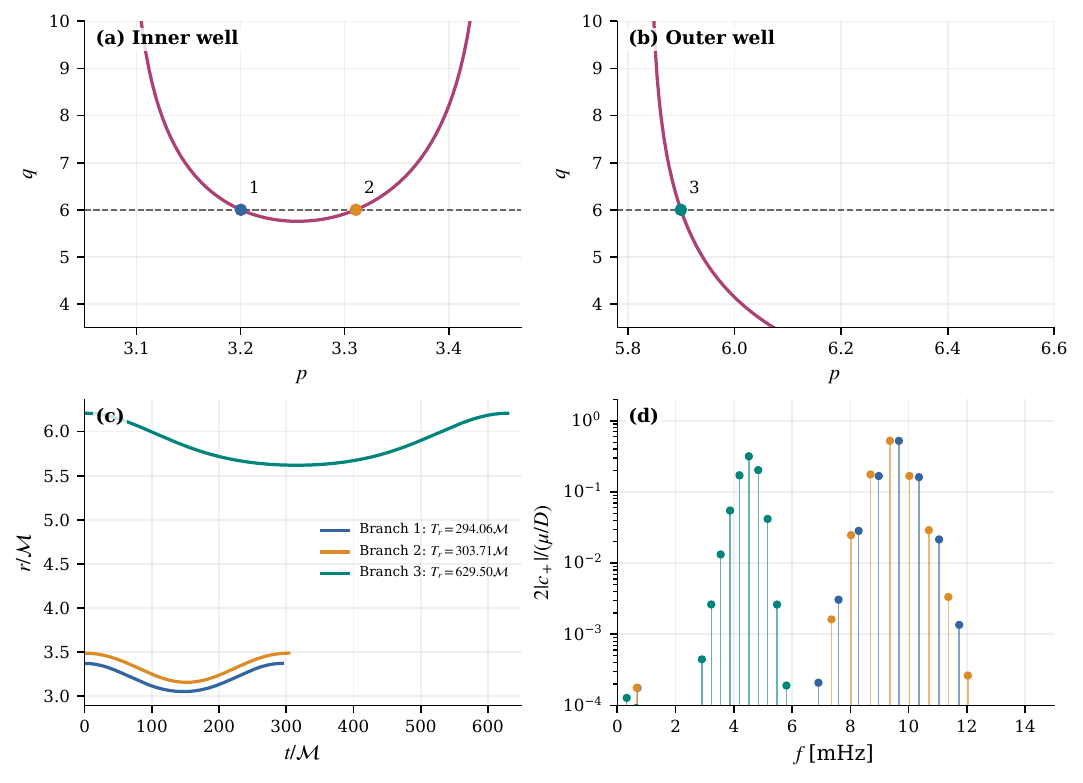}
\caption{Nonunique $(q,e)$ labels at $e=0.05$ in the benchmark spacetime. (a),(b) The line $q=6$ intersects the inner family twice and the outer family once. (c) The three radius--time profiles. (d) The plus-polarization Fourier amplitudes, normalized by $\mu/D$, for a central mass $\MM=10^6M_\odot$. Absolute frequencies distinguish the branches even though their winding ratio is identical.}
\label{fig:triple}
\end{figure*}

For Eq.~\eqref{eq:benchmark}, $e=0.05$, and $q_\star=6$, three solutions are found (Table~\ref{tab:triple}). The inner allowed range is approximately $3.09262<p<3.43610$, where $q$ has a minimum near $5.755$. A target of six therefore intersects this family twice. The outer allowed family starts at $p\simeq5.84162$ and supplies the third solution. Figure~\ref{fig:triple} shows both frequency-ratio branches and their different time and spectral scales.

The ratio $\Omega_\phi/\Omega_r$ equals seven for all three trajectories, while their individual radial and azimuthal frequencies distinguish the branches. The result establishes nonuniqueness of the extended orbital label $(q,e)$: a branch index completes the specification of $p,E,\mathcal{L}$, and the waveform. These $e=0.05$ examples are nearly circular. Their large winding ratio reflects a small radial restoring frequency relative to the azimuthal motion.

\subsubsection{A comparison family outside the inner band}
For a more eccentric comparison we fix $q=4/3$, $(z,w,v)=(3,1,1)$, and $e=0.5$, and select the outermost physical root in each geometry. Table~\ref{tab:outer} records the results. This prescription holds the turning-point eccentricity and orbital topology fixed, allowing $E$ and $\mathcal{L}$ to adjust with the geometry.

The compact-hair cases $\eh=1$ and $10$ have nearly identical outer orbital periods: their fractional difference is $5.25\times10^{-10}$. Their periapses are near $x_p=4.925$, where the exponential is already strongly suppressed. Increasing the scale to $\eh=29$ changes the period by only $0.186\%$ relative to $\eh=1$, whereas the shadow radius changes by $11.48\%$. The contrast follows from the different radial regions sampled by the outer eccentric trajectory and the photon capture boundary.

\begin{table*}[t]
\caption{Outer $(3,1,1)$ comparison family with $e=0.5$. For the Bardeen row $g=0.45,s=0$; all hairy rows have $g=0.45,s=0.25$. The shadow-size deviation is $\delta=b_c/(3\sqrt3)-1$.}
\label{tab:outer}
\begin{ruledtabular}
\begin{tabular}{lrrrrrrr}
Geometry & $x_+$ & $b_c$ & $\delta$ & $p$ & $E$ & $\mathcal{L}$ & $T_r$\\
\hline
Schwarzschild & 2.000000 & 5.196152 & 0 & 7.660064 & 0.958509666 & 3.647623 & 378.380240\\
Bardeen & 1.831692 & 5.008373 & $-0.036138$ & 7.288980 & 0.956497988 & 3.574503 & 355.219288\\
Hairy, $\eh=1$ & 1.879705 & 5.059010 & $-0.026393$ & 7.386781 & 0.957045869 & 3.593811 & 361.270444\\
Hairy, $\eh=10$ & 1.636575 & 5.044808 & $-0.029126$ & 7.386781 & 0.957045869 & 3.593811 & 361.270444\\
Hairy, $\eh=29$ & 1.365663 & 4.478157 & $-0.138178$ & 7.373435 & 0.956990193 & 3.592648 & 360.599917
\end{tabular}
\end{ruledtabular}
\end{table*}

\subsection{Conservative quadrupole gravitational-wave proxies}
\label{sec:waveforms}
\subsubsection{Time map and full quadrupole projection}
We construct the leading mass-quadrupole waveform by mapping an exact geodesic of the chosen background to flat spherical coordinates in the radiation formula \cite{BabakEtAl2007,Meng2025,Huang2026Bardeen}. 
Gong et al. used a numerical kludge to compute gravitational waveforms from periodic orbits around a regular black hole with a Minkowski core~\cite{Gong:2025mne}.
This numerical-kludge prescription retains the exact conservative time map and orbital motion of the specified metric.

In this subsection overdots denote differentiation with respect to coordinate time. With $U=\dd x/\dd\tau$, the kinematic quantities are
\begin{align}
\dot x&=\frac F E U,\qquad \dot\phi=\frac{F\mathcal{L}}{Ex^2},
\label{eq:kin1}\\
\ddot x&=\frac{FF'\mathcal R-\tfrac12F^2V_{\mathcal{L}}'}{E^2},
\label{eq:kin2}\\
\ddot\phi&=\dot\phi\left(\frac{F'}F-\frac2x\right)\dot x.
\label{eq:kin3}
\end{align}
For $\boldsymbol X=(x\cos\phi,x\sin\phi,0)$, these yield
\begin{align}
\boldsymbol v&=\dot x\boldsymbol e_r+x\dot\phi\boldsymbol e_\phi,\\
\boldsymbol a&=(\ddot x-x\dot\phi^2)\boldsymbol e_r
+(x\ddot\phi+2\dot x\dot\phi)\boldsymbol e_\phi.
\end{align}
Analytic accelerations avoid numerical differentiation of a strongly oscillating interpolated trajectory.

For the small mass $\mu$ at distance $D$, define
\begin{equation}
S_{ij}=a_iX_j+X_i a_j+2v_i v_j.
\end{equation}
The trace-free quadrupole is $I_{ij}=\mu(X_iX_j-\delta_{ij}X^2/3)$. Its trace term vanishes under the polarization contractions. With orthonormal transverse basis vectors
\begin{align}
\boldsymbol e_\theta&=(\cos\iota\cos\varphi_o,\cos\iota\sin\varphi_o,-\sin\iota),\\
\boldsymbol e_\varphi&=(-\sin\varphi_o,\cos\varphi_o,0),
\end{align}
the complete leading quadrupole polarizations are
\begin{align}
h_+&=\frac\mu D(e_\theta^ie_\theta^j-e_\varphi^ie_\varphi^j)S_{ij},
\label{eq:hplus}\\
h_\times&=\frac{2\mu}D e_\theta^ie_\varphi^j S_{ij}.
\label{eq:hcross}
\end{align}
The radial and azimuthal velocity and acceleration terms are retained in both polarizations, including the mixed contributions generated by eccentric motion.

\begin{figure*}[t]
\includegraphics[width=\textwidth]{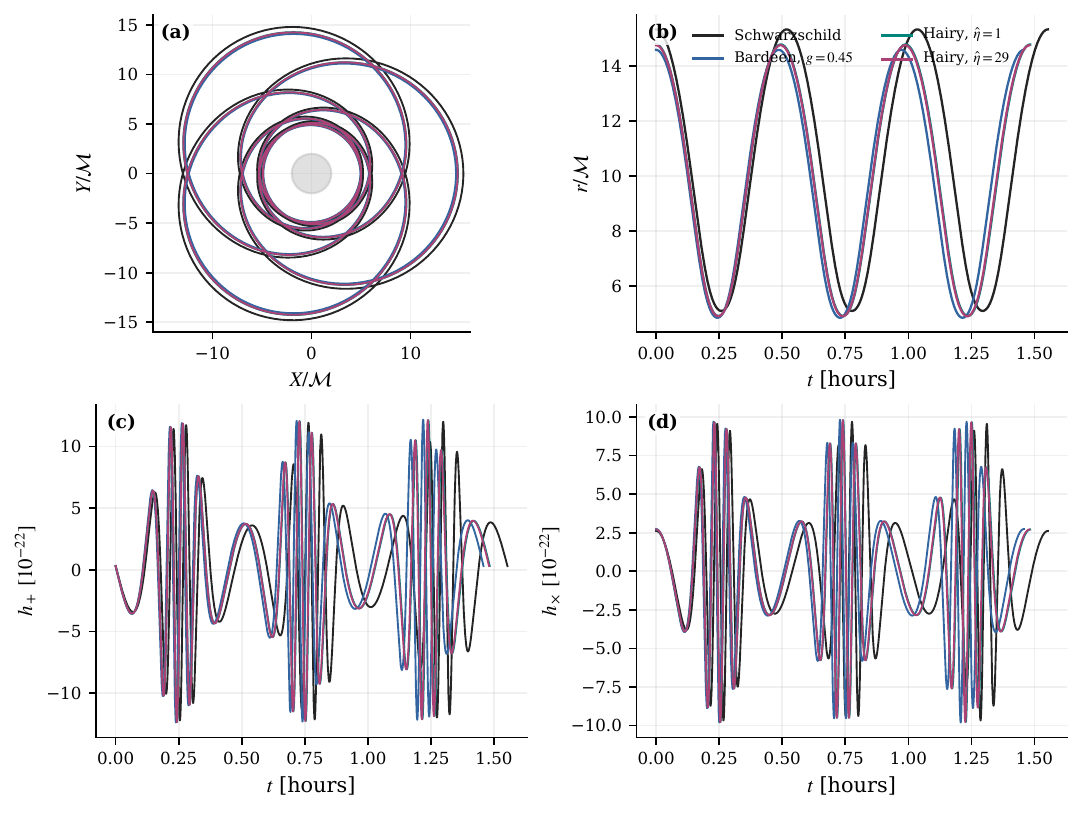}
\caption{Outer $(3,1,1)$ geodesics with $e=0.5$ and their leading mass-quadrupole waveform proxies. Panels show spatial trajectories, radius as a function of time, and the two polarizations. Physical scales and viewing angles are specified in Sec.~\ref{sec:waveforms}. Each curve spans three radial periods, a full spatial and quadrupole closure for $z=3$. The gray central disk in (a) marks the Schwarzschild horizon for reference. The $\eh=1$ curve also represents the numerically coincident $\eh=10$ waveform at the displayed scale.}
\label{fig:waveforms}
\end{figure*}

Figure~\ref{fig:waveforms} uses $\MM=10^6M_\odot$, $\mu=10M_\odot$, $D=200\,{\rm Mpc}$, $\iota=\pi/3$, and $\varphi_o=\pi/4$. Both the central mass and the small-body mass are taken as detector-frame masses, with $D$ the luminosity distance. The unit conversion is
\begin{equation}
t_\MM=\frac{G\MM}{c^3}=4.92549095~{\rm s}
\quad\hbox{for }\MM=10^6M_\odot.
\label{eq:timescale}
\end{equation}
The strain scale is $G\mu/(c^2D)=2.39271\times10^{-21}$ for the stated example. Frequencies scale inversely with $\MM$, and strain scales linearly with $\mu/D$ at fixed dimensionless trajectory. These mass scales produce millihertz signals of interest to space-based observatories \cite{AmaroSeoane2017}.

\subsubsection{Phase diagnostics and spectral periods}
The eccentric complex quadrupole contains
\begin{align}
\frac{\dd^2}{\dd t^2}(x^2e^{2i\phi})
=e^{2i\phi}\big[&2(\dot x^2+x\ddot x)-4x^2\dot\phi^2
\nonumber\\
&+i(8x\dot x\dot\phi+2x^2\ddot\phi)\big].
\label{eq:phase}
\end{align}
Here $2\phi$ isolates the azimuthal carrier phase, while the complex prefactor carries an additional contribution from radial motion.

\begin{figure*}[t]
\includegraphics[width=\textwidth]{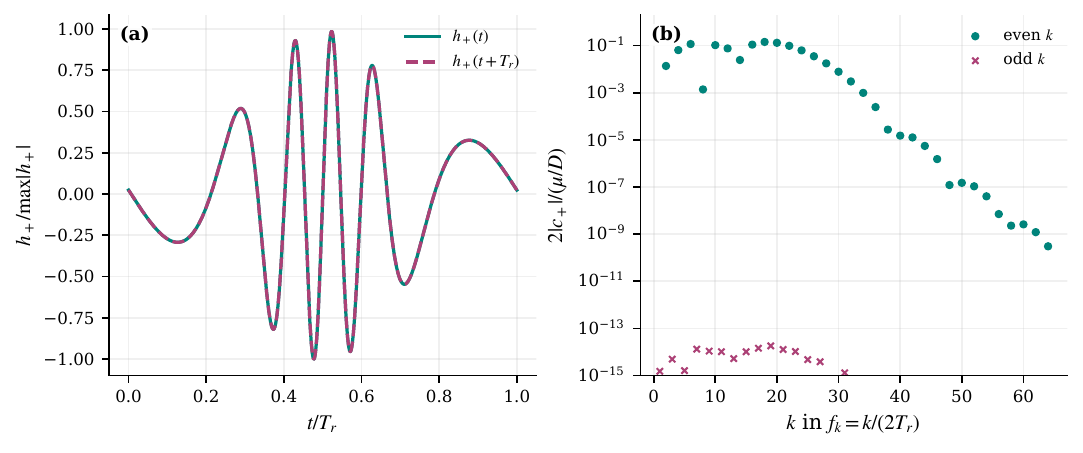}
\caption{Quadrupole repetition for a $(2,1,1)$ orbit with $e=0.5$, $g=0.45,s=0.25,\eh=1$. (a) The plus polarization repeats after one radial period although the spatial orbit requires two. (b) A Fourier transform over $2T_r$ has suppressed odd harmonics, as required by the inversion symmetry of the mass quadrupole.}
\label{fig:period}
\end{figure*}

The quadrupole is invariant under $\boldsymbol X\mapsto-\boldsymbol X$. After $k$ radial cycles, the spatial state rotates by $2\pi kN/z$. The quadrupole returns when $2kN/z$ is an integer. Since $\gcd(N,z)=1$, the generic eccentric quadrupole period is therefore
\begin{equation}
T_h=\frac{z}{\gcd(z,2)}T_r.
\label{eq:waveperiod}
\end{equation}
Special projections or circular limits can have additional degeneracies; Eq.~\eqref{eq:waveperiod} gives the generic full-tensor eccentric result. For even $z$, analysis over the longer spatial closure $zT_r$ yields vanishing odd Fourier harmonics. The explicit $z=2$ check is shown in Fig.~\ref{fig:period}.

\begin{figure*}[t]
\includegraphics[width=\textwidth]{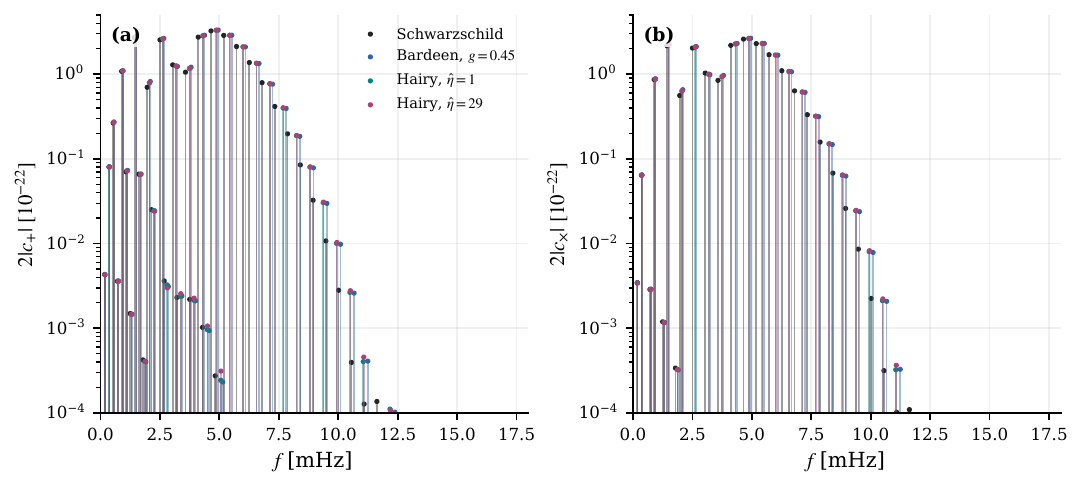}
\caption{Fourier-series amplitudes for the two polarizations of the outer $(3,1,1)$ family, using a full $T_h=3T_r$ interval and $24576$ uniform time samples. Physical scales match Fig.~\ref{fig:waveforms}. Markers show discrete line amplitudes. The change in line locations reflects the changed orbital period under the stated matching prescription.}
\label{fig:spectra}
\end{figure*}

\begin{samepage}
On a full waveform period, the Fourier-series convention is
\begin{equation}
c_k=\frac1{T_h}\int_0^{T_h}h(t)e^{-2\pi ikt/T_h}\dd t,
\qquad f_k=\frac{k}{T_h t_\MM}.
\label{eq:fourier}
\end{equation}
\end{samepage}
For uniformly sampled signals we use $c_k=N_t^{-1}\sum_j
h_j e^{-2\pi ikj/N_t}$. The plotted nonzero-frequency sinusoidal amplitude is $2|c_k|$, with the Nyquist endpoint treated separately. This Fourier-series normalization assigns strain units to each discrete line and removes dependence on the number of repeated waveform cycles. Figure~\ref{fig:spectra} presents the resulting spectra.

More generally, the geodesic signal contains harmonics of $m\Omega_\phi+n\Omega_r$. At fixed rational $q$, the topology fixes their frequency ratios. Line positions then encode an overall period scale, whose interpretation retains a degeneracy with the central mass. Independent mass information, harmonic amplitudes, or further orbital frequencies can supply additional constraints on the geometry.


\subsection{Null capture, shadow bounds, and EHT comparison}
\label{sec:EHT}
\subsubsection{Photon prescription and capture boundary}
We assign the observed light to an independent minimally coupled Maxwell sector, whose rays follow null geodesics of Eq.~\eqref{eq:metric}. This prescription follows the interpretation used in the EHT tests of nonempty Bardeen and Hayward geometries \cite{EHTSgrAVI2022}. The supporting nonlinear electromagnetic sector has its own effective optical geometry \cite{AyonBeato2000,StuchlikSchee2019}.

For a photon with dimensionless impact parameter $b=L_\gamma/(\MM E_\gamma)$, define $W(x)=F(x)/x^2$. Its radial potential is
\begin{equation}
\left(\frac{\dd x}{\dd\lambda}\right)^2
=E_\gamma^2[1-b^2W(x)].
\end{equation}
Circular null orbits satisfy
\begin{equation}
xF'-2F=0,
\label{eq:photon}
\end{equation}
and an unstable orbit has $W''<0$. If several exterior maxima exist, capture from infinity is controlled by the global maximum:
\begin{equation}
b_c=\left[\max_{x>x_+}W(x)\right]^{-1/2}.
\label{eq:bcglobal}
\end{equation}
For a single relevant maximum, this reduces to $b_c=x_{
\ph}/\sqrt{F(x_{
\ph})}$. A static observer outside the capture photon sphere, at $x_o>x_{\rm ph}$, measures $\sin\vartheta_{\rm sh}=b_c\sqrt{F(x_o)}/x_o$; at astronomical distances the angular diameter is $2b_cG\MM/(c^2D_A)$, with $D_A$ the angular-diameter distance and $\MM$ the source-frame ADM mass. The optical conversion thus uses angular-diameter distance and source-frame mass, while the waveform example uses luminosity distance and detector-frame masses. Spherical symmetry makes the geometric critical curve circular; the emission model determines the brightness distribution around that curve.

The positive-parameter mass function yields useful exact checks. Because $x_+\le2$, the point $x=3$ is exterior. Thus
\begin{equation}
W_{\max}\ge W(3)\ge\frac1{27},\qquad
b_c\le3\sqrt3,
\label{eq:bound}
\end{equation}
irrespective of the number of photon barriers. Moreover, $x_{
\ph}=3m/\MM-x(m/\MM)'\le3$ at a photon orbit. These model-specific proofs are consistent with established black-hole size inequalities \cite{LuLyu2020}.

\begin{figure*}[t]
\includegraphics[width=\textwidth]{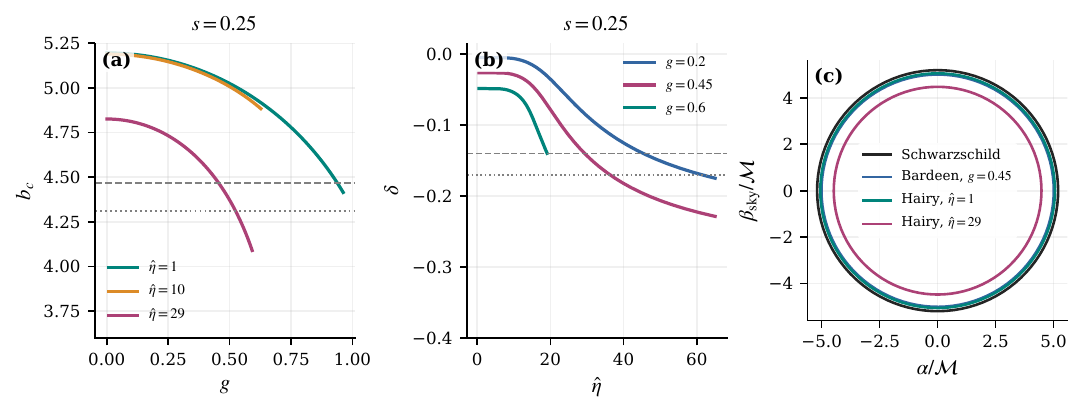}
\caption{Background-ray shadows at fixed ADM mass. (a) Shadow radius versus charge at $s=0.25$ for three hair scales. (b) Shadow deviation versus hair scale. Dashed and dotted lines denote the selected Keck and VLTI lower limits. (c) Circular critical curves of the reference geometries. The vertical screen coordinate $\beta_{\rm sky}$ labels position in the observer's image plane.}
\label{fig:shadows}
\end{figure*}

At fixed $s$ and fixed ADM mass,
\begin{equation}
\partial_gF=\frac{6(1-s)gx^2}{(x^2+g^2)^{5/2}}\ge0,
\qquad
\partial_{\eh}F=\frac{x^2}{\eh^2}e^{-u}>0.
\label{eq:monotone}
\end{equation}
The capture shadow is consequently nonincreasing with either $g$ or $\eh$ along black-hole branches: previous exterior points remain exterior when $F$ increases, and the global maximum of $W$ is nondecreasing. The response to $s$ depends on the distribution regime. Shadow sizes and critical curves are shown in Fig.~\ref{fig:shadows}.

\subsubsection{Calibrated shadow intervals}
The EHT calibration relates the bright-ring diameter inferred from interferometric images to the geometric capture diameter. We use the published calibrated deviation
\begin{equation}
\delta=\frac{b_c}{3\sqrt3}-1
\label{eq:delta}
\end{equation}
to compare the geometric prediction with those results. The \texttt{eht-imaging} plus GRMHD-calibration results in Table~2 of Ref.~\cite{EHTSgrAVI2022} give
\begin{align}
\delta_{
\rm VLTI}&=-0.08^{+0.09}_{-0.09},\\
\delta_{
\rm Keck}&=-0.04^{+0.09}_{-0.10},
\label{eq:EHTnumbers}
\end{align}
at the quoted 68-percent credible level. The VLTI and Keck choices are alternative stellar mass-to-distance priors applied to the same EHT image data. We therefore retain their separate consistency sets,
\begin{align}
\mathcal A_{
\rm VLTI}&=\{(g,s,\eh):\hbox{BH},\ -0.17\le\delta\le0.01\},\\
\mathcal A_{
\rm Keck}&=\{(g,s,\eh):\hbox{BH},\ -0.14\le\delta\le0.05\}
\label{eq:sets}
\end{align}
with each set defined by the preimage of its calibrated scalar interval. The upper inequalities are automatic in our domain because $\delta\le0$. The quoted credibility attaches to the original one-dimensional shadow-deviation interval; the resulting regions describe conditional consistency in metric parameter space.

\begin{figure*}[t]
\includegraphics[width=\textwidth]{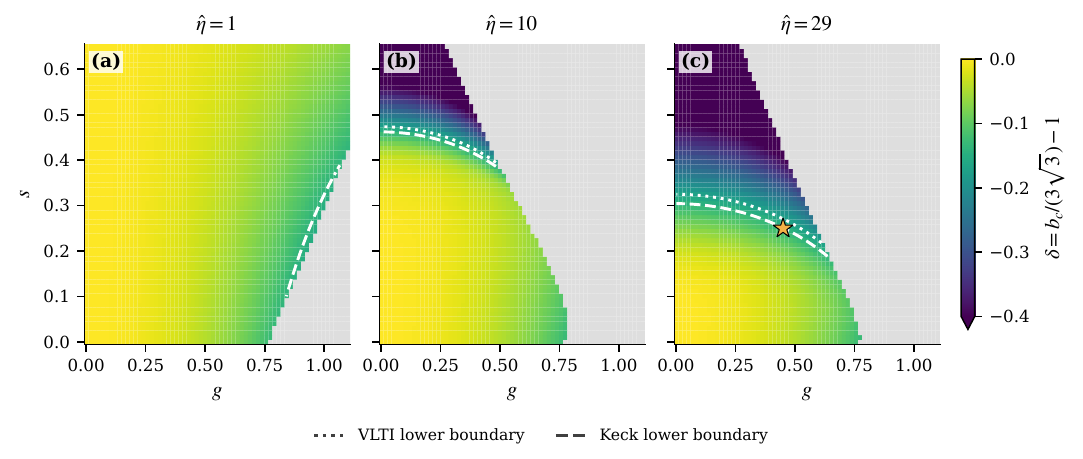}
\caption{Conditional shadow-size consistency maps in $(g,s)$ at three fixed $\eh$. Color gives $\delta$, saturating below $-0.4$ as indicated by the colorbar extension, with gray marking horizonless points. White dotted and dashed contours are $\delta=-0.17$ and $-0.14$; their larger-shadow sides pass the VLTI and Keck interval checks respectively. The star marks the benchmark in Eq.~\eqref{eq:benchmark}. The maps use $65\times65$ samples per panel; one-dimensional endpoints quoted in the text are root-refined.}
\label{fig:EHTmaps}
\end{figure*}

Figure~\ref{fig:EHTmaps} maps these sets at selected hair scales. Gray points denote horizonless configurations, while the colored domain contains the black-hole solutions. Each boundary depends on the fixed parameters and the adopted photon prescription. Published M87* results provide a secondary, approximately 17-percent Schwarzschild-size reference \cite{Psaltis2020,EHTM87VI2019,Kocherlakota2021}. The two astrophysical systems carry independent dimensionless hair parameters, and the maps shown here use the selected Sgr~A* calibrations.

For the benchmark,
\begin{equation}
b_c=4.47815677527,\qquad \delta=-0.13817832677.
\label{eq:benchmarkshadow}
\end{equation}
It passes both selected Sgr~A* checks. On the slice $g=0.45,s=0.25$, monotonicity permits direct inversion of the lower endpoints:
\begin{align}
\eh&\le29.34590275 &&(\hbox{Keck interval}),\\
\eh&\le36.24333535 &&(\hbox{VLTI interval}).
\label{eq:hlimits}
\end{align}
Combining these geometric tests with the stability fold gives the open window
\begin{equation}
27.86087255<\eh<29.34590275
\label{eq:overlapwindow}
\end{equation}
with disconnected stable bands and consistency under both alternative mass-to-distance priors. The confidence levels remain those of the original scalar calibrations. The displayed digits record the numerical inversion of their fixed endpoints, while the observational accuracy is set by the published EHT uncertainties.

\subsection{Identifiable combinations and exterior screening}
\label{sec:identifiability}
\subsubsection{An exact degeneracy}
The transformation
\begin{equation}
(\beta,\gamma)\mapsto(c\beta,\gamma/c)
\label{eq:exactdeg}
\end{equation}
leaves $a=\beta\gamma$ and the metric invariant. Every metric-only geodesic, shadow, or waveform proxy is therefore invariant. If both positive factors are placed in a Fisher matrix, their logarithmic derivative columns are identical,
\begin{equation}
\partial_{\ln\beta}\mathcal O=
\partial_{\ln\gamma}\mathcal O,
\end{equation}
so the information matrix has an exact null direction at any measurement precision. The identifiable hair coordinate is the product $a$. The even dependence on $Q$ similarly restricts the background information to its magnitude. Parameter inference should therefore use combinations that respect these structural symmetries \cite{Vallisneri2008}.

\subsubsection{Leading screened exterior response}
When $g^2/x^2\ll1$ and $u\gg1$ throughout the relevant exterior interval,
\begin{align}
F={}&1-\frac2x+\frac{3A}{x^3}
-\frac{15(1-s)g^4}{4x^5}+
\frac{2s}{x}e^{-u}+O(g^6/x^7),\nonumber\\
A={}&(1-s)g^2.
\label{eq:screened}
\end{align}
Expanding the circular and photon equations to first order in $A$ gives
\begin{align}
x_{
\ph}&=3-\frac56A+O(A^2,g^4,e^{-u_{
\ph}}),\\
b_c&=3\sqrt3\left(1-\frac A6\right)+\cdots,\\
x_{
\rm mb}&=4-\frac98A+\cdots,\\
x_{
\ms,\rm out}&=6-\frac{19}{12}A+\cdots,\label{eq:expansions}\\
E_{
\ms}&=\sqrt{\frac89}\left(1-\frac A{72}\right)+\cdots,\\
\mathcal{L}_{
\ms}&=2\sqrt3\left(1-\frac{7A}{72}\right)+\cdots,\\
\Omega_{
\ms}&=\frac1{6\sqrt6}\left(1+\frac A3\right)+\cdots.
\end{align}
The omitted terms include higher powers of the small charge and exponential corrections weighted by polynomials in $u$. A controlled truncation requires these derivative corrections to remain small as well as $e^{-u}$ itself. The multiband solutions and their bifurcation points are computed with the exact lapse and its exact derivatives.

\begin{figure*}[t]
\includegraphics[width=\textwidth]{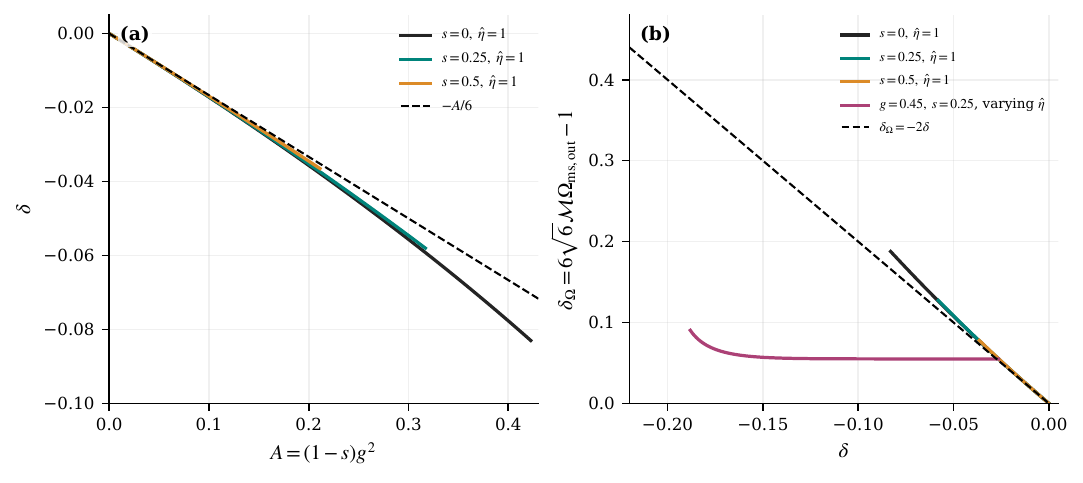}
\caption{Screened response and its breakdown. (a) The shadow deviation for compact hair approximately follows $-A/6$, with $A=(1-s)g^2$. (b) The leading relation $\delta_\Omega=-2\delta$ compared with exact results. The magenta curve varies the distribution scale at fixed $g=0.45,s=0.25$ and uses the outer stable branch. Extended hair modifies the shadow substantially before producing a comparable outer-orbit response.}
\label{fig:screening}
\end{figure*}

At this order, $\delta=-A/6$, while $\delta_\Omega=6\sqrt6\Omega_{
\ms}-1=A/3$. Consequently,
\begin{equation}
\delta_\Omega+2\delta=0+\hbox{higher-order terms}.
\label{eq:nullrelation}
\end{equation}
Equivalently, $2\sqrt2b_c\Omega_{
\ms}=1+A/6+\cdots$. Figure~\ref{fig:screening} compares exact numerical results with these relations. The compact-hair curves approximately collapse when expressed in terms of $A$, whereas an extended distribution moves away from the screened relation. The departure measures how the extended source breaks the common leading response of the two sectors.

Keeping a small exponential perturbation at the Schwarzschild photon radius gives a useful local expansion,
\begin{align}
\delta&=-\frac A6-se^{-u_3}+\cdots,\\
x_{
\ph}&=3-\frac56A-3s(1+u_3)e^{-u_3}+\cdots,
\qquad u_3=\frac{27}{2s\eh}.
\label{eq:expo_shadow}
\end{align}
It clarifies why a shadow near $x\sim3$ can respond to the distribution scale while an eccentric orbit with $x_p\gtrsim5$ is nearly insensitive to it. At leading screened order both sectors constrain the same combination $A$. Separating the charge and hair fraction therefore depends on higher-order terms or on the additional radial structure of an extended source.

\section{Axial perturbations and mode stability}\label{sec:axial}

The odd-parity response is described by an effective anisotropic source,
\begin{equation}
T_{\mu\nu}=(\rho+p_t)u_\mu u_\nu+p_tg_{\mu\nu}
+(p_r-p_t)n_\mu n_\nu,
\label{eq:axial_effective_source}
\end{equation}
where $\rho$, $p_r$, and $p_t$ are the energy density, radial pressure, and tangential pressure, respectively. In the static background, $u^\mu=(f^{-1/2},0,0,0)$ and $n^\mu=(0,f^{1/2},0,0)$, satisfying $u^\mu u_\mu=-1$, $n^\mu n_\mu=1$, and $u^\mu n_\mu=0$. The background Einstein equations imply
\begin{equation}
8\pi\rho=\frac{1-f-rf'}{r^2},\qquad
p_r=-\rho,\qquad
8\pi p_t=\frac{f''}{2}+\frac{f'}{r}.
\label{eq:axial_background_stress}
\end{equation}
A prime denotes differentiation with respect to $r$.

Scalar density and pressure perturbations are absent by parity in the odd sector. To close the axial system, we fix the covariant angular matter variables, $\delta u_A=\delta n_A=0$, and assume no additional independent odd-parity stress~\cite{Chakraborty:2024gcr}. In the Regge--Wheeler gauge, these assumptions give the following odd-parity perturbations of the energy-momentum tensor:
\begin{equation}
\delta T_{iA}=p_t h_{iA}, \qquad
\delta T_{AB}^{\mathrm{odd}}=0,
\end{equation}
where $i\in\{t,r\}$ and $A\in\{\theta,\phi\}$. This covariant source prescription retains the stress variation induced by the metric perturbation. The corresponding linearized Einstein equations are $\delta G_{iA}=8\pi p_t h_{iA}$ and $\delta G_{AB}^{\mathrm{odd}}=0$.

For radiative multipoles $\ell\geq2$, the nonzero metric amplitudes in the Regge--Wheeler gauge are written as
\begin{equation}
h_{tA}=H_0(r)S_A^{\ell m}e^{-i\omega t},\qquad
h_{rA}=H_1(r)S_A^{\ell m}e^{-i\omega t},
\label{eq:axial_metric_perturbations}
\end{equation}
where $S_A^{\ell m}$ are axial vector spherical harmonics. The angular and radial Einstein equations give
\begin{align}
f(fH_1)'+i\omega H_0&=0,
\label{eq:axial_constraint}\\
\left[r^2\omega^2-(\ell-1)(\ell+2)f\right]H_1
-i\omega r^2H_0'+2i\omega rH_0&=0.
\label{eq:axial_radial}
\end{align}
For $\omega\neq0$, introduce
\begin{equation}
\Psi=\frac{fH_1}{r},\qquad
\frac{dr_*}{dr}=\frac{1}{f},\qquad
H_0=\frac{if}{\omega}(r\Psi)',
\label{eq:axial_master_variable}
\end{equation}
where the last relation follows from Eq.~\eqref{eq:axial_constraint}. Eliminating the metric amplitudes yields
\begin{equation}
\frac{d^2\Psi}{dr_*^2}
+\left[\omega^2-V_{\mathrm{ax}}(r)\right]\Psi=0,
\label{eq:axial_master_equation}
\end{equation}
where, under the stated closure,
\begin{equation}
V_{\mathrm{ax}}(r)=f(r)\left[
\frac{\ell(\ell+1)}{r^2}
+\frac{2[f(r)-1]}{r^2}
-\frac{f'(r)}{r}\right].
\label{eq:axial_potential_general}
\end{equation}
The remaining $tA$ component of the linearized Einstein equations is automatically satisfied once the master equation and the reconstruction relations for $H_0$ and $H_1$ are used. For the hairy Bardeen black hole, the axial effective potential is
\begin{equation}
\begin{aligned}
V_{\mathrm{ax}}(r)=f(r)\Bigg[
&\frac{\ell(\ell+1)}{r^2}
-\frac{6Mr^2}{(r^2+Q^2)^{5/2}} \\
&-\frac{3a}{r^3}\left(1-e^{-r^3/(a\eta)}\right)
+\frac{3}{\eta}e^{-r^3/(a\eta)}\Bigg].
\label{eq:axial-potential}
\end{aligned}
\end{equation}
The limit $\beta\to0$ recovers the axial effective potential of the Bardeen background. A further limit $Q\to0$ then yields the Schwarzschild Regge-Wheeler potential.

For the time dependence $e^{-i\omega t}$, the QNM boundary conditions are purely ingoing at the event horizon and purely outgoing at spatial infinity:
\begin{equation}
\Psi\sim
\begin{cases}
e^{-i\omega r_*}, & r_*\to-\infty,\\
e^{+i\omega r_*}, & r_*\to+\infty.
\end{cases}
\label{eq:axial_qnm_boundary_conditions}
\end{equation}

\subsection{Positive axial operator}
The mass representation makes the sign of the potential transparent. Using $rf'=1-f-2m'$ in Eq.~\eqref{eq:axial_potential_general} gives
\begin{equation}
 V_{\rm ax}=\frac{f}{r^2}
 \left[\ell(\ell+1)-3+3f+2m'\right].
 \label{eq:axial_positive}
\end{equation}
Since $f>0$ in the static exterior, $m'\geq0$, and $\ell\geq2$, the potential is strictly positive there. This yields a direct mode-stability result for the axial system. To see this, suppose a QNM has $\omega=\omega_R+i\sigma$ with $\sigma>0$. Its radiative boundary conditions make the mode decay at both ends of the tortoise coordinate. Multiplication of the master equation by $\Psi^*$ and integration then give
\begin{equation}
 \int_{-\infty}^{\infty}
 \left(|\partial_{r_*}\Psi|^2+V_{\rm ax}|\Psi|^2\right)\dd r_*
 =\omega^2\int_{-\infty}^{\infty}|\Psi|^2\dd r_*.
 \label{eq:axial_energy_identity}
\end{equation}
The imaginary part enforces $\omega_R=0$, while the real part would equate a positive quadratic form to $-\sigma^2\|\Psi\|^2$. The contradiction establishes mode stability for all radiative multipoles throughout the positive-parameter black-hole domain of the adopted axial equations.

\subsection{Large-multipole connection to the shadow}
The same wave operator connects the axial spectrum with null capture. For large $\ell$,
\begin{equation}
 \MM^2V_{\rm ax}=\ell(\ell+1)\frac{F(x)}{x^2}+O(1).
\end{equation}
For the isolated, nondegenerate capture maximum of $F/x^2$, the leading barrier expansion gives the geodesic--QNM correspondence \cite{Cardoso2009}:
\begin{equation}
 \MM\omega_{\ell n}
 =\left(\ell+\frac12\right)\widehat\Omega_{\rm ph}
 -i\left(n+\frac12\right)\widehat\lambda_{\rm ph}
 +O(\ell^{-1}),
 \label{eq:eikonal_connection}
\end{equation}
where $n$ is the overtone number and
\begin{align}
 \widehat\Omega_{\rm ph}
 &=\frac{\sqrt{F(x_{\rm ph})}}{x_{\rm ph}}=\frac1{b_c},\\
 \widehat\lambda_{\rm ph}^2
 &=\left.\frac{F(2F-x^2F'')}{2x^2}\right|_{x=x_{\rm ph}}.
 \label{eq:photon_lyapunov}
\end{align}
Here $b_c$ is the ADM-normalized impact parameter used in Sec.~\ref{sec:EHT}, and hats denote multiplication of a dimensional frequency by $\MM$. Thus the shadow size fixes the leading axial oscillation scale, while the curvature of the null barrier fixes its leading damping scale.

\section{Quasinormal spectra and time-domain response}
\label{sec:qnm_results}
We now evaluate the axial system through independent frequency-domain and characteristic time-domain calculations. The tables use $M=1$ and $\gamma=M$, varying $Q/M$, $\beta$, and $\eta/M^2$ separately. The exact product $a=\beta\gamma$ fixes the redundancy between the two hair-amplitude parameters.

\subsection{Boundary factorization and pseudospectral method}
For the nondegenerate horizons in the numerical scans, the frequency-domain calculation uses the compact coordinate $y=r_h/r$. For the time convention $e^{-i\omega t}$, we write
\begin{equation}
\Psi(y)=e^{i\omega r_h/y}\,
y^{-2i\mathcal M\omega}(1-y)^{-i\omega/f'_h}\,U(y),
\label{eq:axial_explicit_factor}
\end{equation}
where $f'_h=f'(r_h)$ and $\mathcal M=M+\beta\gamma/2$. The logarithmic phase at infinity therefore contains the ADM mass. The factor $(1-y)^{-i\omega/f'_h}$ supplies the ingoing horizon behavior, while the exponential and $y$ power supply the outgoing asymptotic behavior. After extracting the prescribed ingoing and outgoing asymptotic factors, we discretize the reduced equation for $U(y)$.

To construct the collocation operator explicitly, define
\begin{align}
S(y)&=\frac{r_h}{y}-2\mathcal M\ln y
-\frac{\ln(1-y)}{f'_h},\\
A(y)&=\frac{f^2y^4}{r_h^2},\qquad
B(y)=\frac{2f^2y^3+ff_{,y}y^4}{r_h^2}.
\end{align}
Here $f_{,y}$ denotes differentiation of $f(r_h/y)$ with respect to $y$. Substitution gives
\begin{align}
A U''+(B+2i\omega AS')U'
\nonumber\\
\quad+\left[-V_{\rm ax}+i\omega(AS''+BS')
+\omega^2(1-AS'^2)\right]U=0.
\label{eq:axial_factored_QEP}
\end{align}
Primes on $S$ and $U$ in this equation denote $y$ derivatives. After simplifying Eq.~\eqref{eq:axial_factored_QEP}, we evaluate the coefficient functions at both endpoints using their analytic limits and replace the $y$ derivatives with Chebyshev--Lobatto differentiation matrices. At the nodes $y_j=[1+\cos(j\pi/N)]/2$, the resulting system is
\begin{equation}
 (A_0+\omega A_1+\omega^2 A_2)\mathbf U=0.
\end{equation}
We linearize this quadratic eigenvalue problem and solve the resulting generalized matrix eigenvalue problem \cite{Jansen2017,Mamani2022,Shen2023,Gan2021Chebyshev,Yang2025HairyQNM,Liu2026Chebyshev}. Within the selected frequency window, we retain the least-damped candidate after checking convergence with increasing $N$ and the normalized matrix residual.

\begin{table*}[t]
\centering
\begingroup
\setlength{\tabcolsep}{10pt}
\renewcommand{\arraystretch}{1.12}
\setlength{\belowcaptionskip}{8pt}

\caption{Fundamental axial quasinormal frequencies $M\omega$ for different $Q/M$, with $M=1$, $\gamma=M$, $\beta=0.2$, and $\eta=200M^2$. The $Q=0$ configuration is included as a singular reference limit.}
\label{tab:qnm-Q}

\begin{tabular}{cccc}
\hline
$Q/M$ & $\ell=2$ & $\ell=3$ & $\ell=4$ \\
\hline
$0.0$ & $0.355545-0.080697\,i$ & $0.569695-0.084360\,i$ & $0.768796-0.085869\,i$ \\
$0.1$ & $0.356194-0.080623\,i$ & $0.570703-0.084292\,i$ & $0.770141-0.085803\,i$ \\
$0.2$ & $0.358180-0.080387\,i$ & $0.573788-0.084078\,i$ & $0.774261-0.085590\,i$ \\
$0.3$ & $0.361630-0.079954\,i$ & $0.579153-0.083680\,i$ & $0.781424-0.085193\,i$ \\
$0.4$ & $0.366789-0.079246\,i$ & $0.587186-0.083019\,i$ & $0.792148-0.084527\,i$ \\
$0.5$ & $0.374088-0.078104\,i$ & $0.598574-0.081927\,i$ & $0.807345-0.083413\,i$ \\
$0.6$ & $0.384304-0.076166\,i$ & $0.614556-0.080024\,i$ & $0.828662-0.081453\,i$ \\
$0.7$ & $0.398933-0.072429\,i$ & $0.637589-0.076248\,i$ & $0.859372-0.077554\,i$ \\
\hline
\end{tabular}

\endgroup
\end{table*}

\begin{table*}[t]
\centering
\begingroup
\setlength{\tabcolsep}{10pt}
\renewcommand{\arraystretch}{1.12}
\setlength{\belowcaptionskip}{8pt}

\caption{Fundamental axial quasinormal frequencies $M\omega$ for different $\beta$, with $M=1$, $\gamma=M$, $Q=0.3M$, and $\eta=200M^2$. The $\beta=0$ configuration corresponds to the hair-free Bardeen black hole.}
\label{tab:qnm-beta}

\begin{tabular}{cccc}
\hline
$\beta$ & $\ell=2$ & $\ell=3$ & $\ell=4$ \\
\hline
$0.0$ & $0.380135-0.087969\,i$ & $0.609306-0.091698\,i$ & $0.822237-0.093137\,i$ \\
$0.1$ & $0.367090-0.082043\,i$ & $0.587449-0.085271\,i$ & $0.792189-0.086476\,i$ \\
$0.2$ & $0.361630-0.079954\,i$ & $0.579153-0.083680\,i$ & $0.781424-0.085193\,i$ \\
$0.3$ & $0.358353-0.079835\,i$ & $0.575275-0.084068\,i$ & $0.776802-0.085564\,i$ \\
$0.4$ & $0.356374-0.080509\,i$ & $0.573444-0.084665\,i$ & $0.774472-0.085891\,i$ \\
$0.5$ & $0.355328-0.081430\,i$ & $0.572518-0.085024\,i$ & $0.773039-0.086067\,i$ \\
$0.6$ & $0.354944-0.082283\,i$ & $0.571937-0.085168\,i$ & $0.772039-0.086186\,i$ \\
$0.7$ & $0.354974-0.082900\,i$ & $0.571483-0.085213\,i$ & $0.771304-0.086288\,i$ \\
$0.8$ & $0.355197-0.083240\,i$ & $0.571094-0.085238\,i$ & $0.770749-0.086376\,i$ \\
$0.9$ & $0.355458-0.083341\,i$ & $0.570761-0.085274\,i$ & $0.770319-0.086448\,i$ \\
\hline
\end{tabular}

\endgroup
\end{table*}

\begin{table*}[t]
\centering
\begingroup
\setlength{\tabcolsep}{10pt}
\renewcommand{\arraystretch}{1.12}
\setlength{\belowcaptionskip}{8pt}

\caption{Fundamental axial quasinormal frequencies $M\omega$ for different values of $\eta$, with $M=1$, $\gamma=M$, $Q=0.3M$, and $\beta=0.2$. }
\label{tab:qnm-eta}

\begin{tabular}{cccc}
\hline
$\eta/M^2$ & $\ell=2$ & $\ell=3$ & $\ell=4$ \\
\hline
$20$  & $0.343771-0.079442\,i$ & $0.551267-0.083062\,i$ & $0.744117-0.084494\,i$ \\
$40$  & $0.345497-0.076936\,i$ & $0.553037-0.080226\,i$ & $0.745976-0.081508\,i$ \\
$60$  & $0.348597-0.075808\,i$ & $0.557172-0.078585\,i$ & $0.750977-0.079537\,i$ \\
$80$  & $0.351532-0.075794\,i$ & $0.561572-0.078400\,i$ & $0.756690-0.079252\,i$ \\
$100$ & $0.354005-0.076301\,i$ & $0.565558-0.078992\,i$ & $0.762095-0.079925\,i$ \\
$120$ & $0.356058-0.077014\,i$ & $0.569040-0.079908\,i$ & $0.766952-0.080996\,i$ \\
$140$ & $0.357779-0.077786\,i$ & $0.572071-0.080919\,i$ & $0.771256-0.082164\,i$ \\
$160$ & $0.359246-0.078550\,i$ & $0.574727-0.081913\,i$ & $0.775063-0.083285\,i$ \\
$180$ & $0.360515-0.079277\,i$ & $0.577070-0.082840\,i$ & $0.778434-0.084301\,i$ \\
$200$ & $0.361630-0.079954\,i$ & $0.579153-0.083680\,i$ & $0.781424-0.085193\,i$ \\
\hline
\end{tabular}

\endgroup
\end{table*}

\subsection{Fundamental-mode parameter dependence}
Tables~\ref{tab:qnm-Q}--\ref{tab:qnm-eta} report the fundamental modes for $\ell=2,3,4$. Along the charge scan, $Q/M=0$ to $0.7$ raises the real frequency and lowers the damping rate for all three multipoles. For $\ell=2$, the endpoints are $M\omega=0.355545-0.080697i$ and $0.398933-0.072429i$: the oscillation frequency increases by about $12.2\%$ and the damping rate decreases by about $10.2\%$.

The hair-amplitude dependence contains competing trends. For $\ell=3,4$, the real frequency decreases over the sampled $\beta$ range; For $\ell=2$, the real part has its smallest tabulated value at $\beta=0.6$ and increases slightly at the subsequent sampled points. The longest tabulated damping time occurs at $\beta=0.3$ for $\ell=2$ and at $\beta=0.2$ for $\ell=3,4$. Oscillation and damping therefore respond differently to the change in the exterior source profile. The $\beta=0$ row supplies the Bardeen reference.

Increasing $\eta/M^2$ from $20$ to $200$ raises the real frequency throughout the sampled range. All three multipoles attain their smallest sampled damping rate at $\eta/M^2=80$, followed by a gradual increase. The time-domain waveforms below illustrate these trends for selected parameter values.

\subsection{A common normalization for the axial scans}
\begin{figure*}[h!]
\centering
\includegraphics[width=0.98\textwidth]{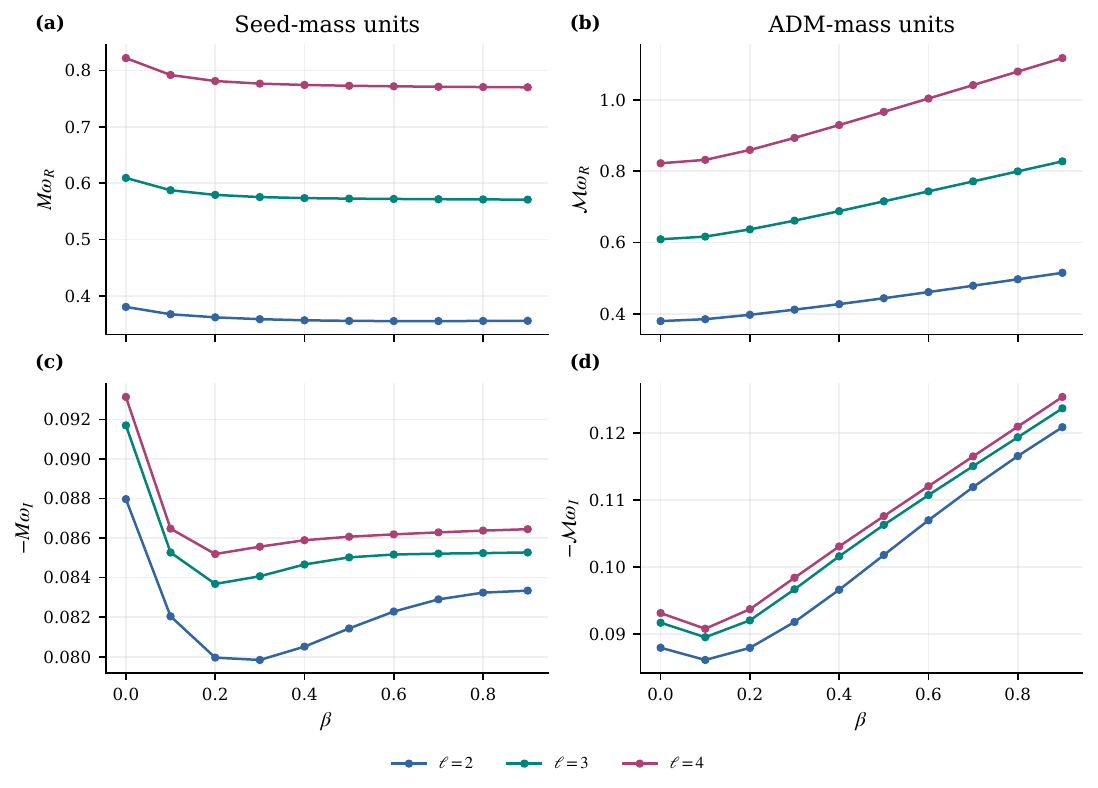}
\caption{The tabulated $\beta$ scan expressed in seed-mass units (left) and ADM-mass units (right). The background parameters are $Q=0.3M$, $\eta=200M^2$, and $\gamma=M$. The upper row shows the oscillation frequency and the lower row the damping rate. The same physical eigenvalues are plotted in both columns, using $\mathcal M/M=1+\beta/2$.}
\label{fig:axial-mass-normalization}
\end{figure*}

The frequency tables use $M=1$, so their entries are $M\omega$. For comparison with the fixed-ADM orbital and shadow calculations, the same physical mode is expressed as
\begin{equation}
\mathcal M\omega=
\left(1+\frac{\beta\gamma}{2M}\right)M\omega.
\label{eq:axial_ADM_rescale}
\end{equation}
The charge and distribution-scale scans have fixed $\beta\gamma$ and therefore a constant conversion factor. The $\beta$ scan changes the total mass as well as the dimensionless geometry. Figure~\ref{fig:axial-mass-normalization} shows the same tabulated frequencies in both mass conventions. Over the displayed $\beta$ range, $\mathcal M\omega_R$ increases for all three multipoles, whereas the seed-normalized real parts decrease or exhibit a shallow minimum. The smallest sampled ADM-normalized damping rate occurs at $\beta=0.1$ for each multipole. This representation isolates the overall mass factor. Along the same sequence, the dimensionless charge and distribution scale follow Eq.~\eqref{eq:qnm_parameter_conversion}.

\subsection{Photon-sphere verification at the multiband benchmark}
At $(g,s,\eh)=(0.45,0.25,29)$, the seed-mass parameters are $Q=0.6M$, $\beta=2/3$, $\gamma=M$, and $\eta=(464/9)M^2$. The null geometry gives
\begin{equation}
 \widehat\Omega_{\rm ph}=0.223306161482,\qquad
 \widehat\lambda_{\rm ph}=0.166716762239.
\end{equation}
The independently computed fundamental axial modes approach Eq.~\eqref{eq:eikonal_connection} as $\ell$ increases. Table~\ref{tab:eikonal} displays the frequencies and the ratios $R_\ell=b_c\operatorname{Re}(\MM\omega)/(\ell+1/2)$ and $D_\ell=-2\operatorname{Im}(\MM\omega)/\widehat\lambda_{\rm ph}$. Both tend to unity, connecting the capture shadow and the adopted axial operator in a controlled large-multipole limit.
\begin{table*}[t]
\caption{Eikonal check at the multiband benchmark.}
\label{tab:eikonal}
\begin{ruledtabular}
\begin{tabular}{cccc}
$\ell$ & $\MM\omega$ & $R_\ell$ & $D_\ell$\\
10 & $2.317643-0.082998i$ & 0.988454 & 0.995673\\
20 & $4.563976-0.083264i$ & 0.996985 & 0.998872\\
40 & $9.036922-0.083334i$ & 0.999229 & 0.999712
\end{tabular}
\end{ruledtabular}
\end{table*}
\subsection{Characteristic evolution and quantitative ringdown checks}

The time-domain master equation is
\begin{equation}
 \partial_t^2\Psi-\partial_{r_*}^2\Psi+V_{\rm ax}\Psi=0,
 \label{eq:axial_time_domain}
\end{equation}
or $4\partial_u\partial_v\Psi+V_{\rm ax}\Psi=0$ in the null coordinates $u=t-r_*$ and $v=t+r_*$. We discretize the wave equation on a uniform null grid with $\Delta u=\Delta v=\Delta$ using the characteristic scheme of Gundlach, Price, and Pullin~\cite{Gundlach1994}:
\begin{equation}
 \Psi_N=\Psi_E+\Psi_W-\Psi_S
 -\frac{\Delta^2}{8}V_S(\Psi_E+\Psi_W)+O(\Delta^4),
 \label{eq:characteristic_update}
\end{equation}
where $S=(u,v)$, $E=(u,v+\Delta)$, $W=(u+\Delta,v)$, $N=(u+\Delta,v+\Delta)$, and $V_S=V_{\rm ax}[r((v-u)/2)]$. The initial data are
\begin{align}
 \Psi(0,v)&=\exp[-(v-v_c)^2/(2\sigma^2)],\nonumber\\
 \Psi(u,0)&=\Psi(0,0),\qquad v_c=20M,\quad\sigma=2M.
 \label{eq:gaussian-initial-data}
\end{align}
We extract the field at $r_*=50M$ and plot the waveforms against the coordinate time $t/M$. The waveforms shown below are computed with $\Delta u=\Delta v=0.1M$. The same Gaussian initial data are used for all parameter configurations.

For a quantitative spectral comparison, we fit the dominant damped oscillation together with a local cubic background,
\begin{align}
\Psi(u)={}&e^{-\Gamma\tau}
\left[A_c\cos(\omega_R\tau)+A_s\sin(\omega_R\tau)\right]\nonumber\\
&+\sum_{j=0}^{3}b_jP_j(2\tau/T-1).
\label{eq:axial_ringdown_fit}
\end{align}
where $\tau=u-u_0$, $u_0=80M$, $T=60M$, and $P_j$ are Legendre polynomials. The polynomial represents the slowly varying local background over the fit interval. We solve linearly for $A_c,A_s,b_j$ at each nonlinear trial $(\omega_R,\Gamma)$. Across the twelve configurations appearing in the four time-domain figures, the relative differences from the frequency-domain values are below $1.6\times10^{-4}$ for $\omega_R$ and $8.0\times10^{-4}$ for $\Gamma=-\omega_I$.

\begin{figure*}[t]
\centering
\includegraphics[width=0.98\textwidth]{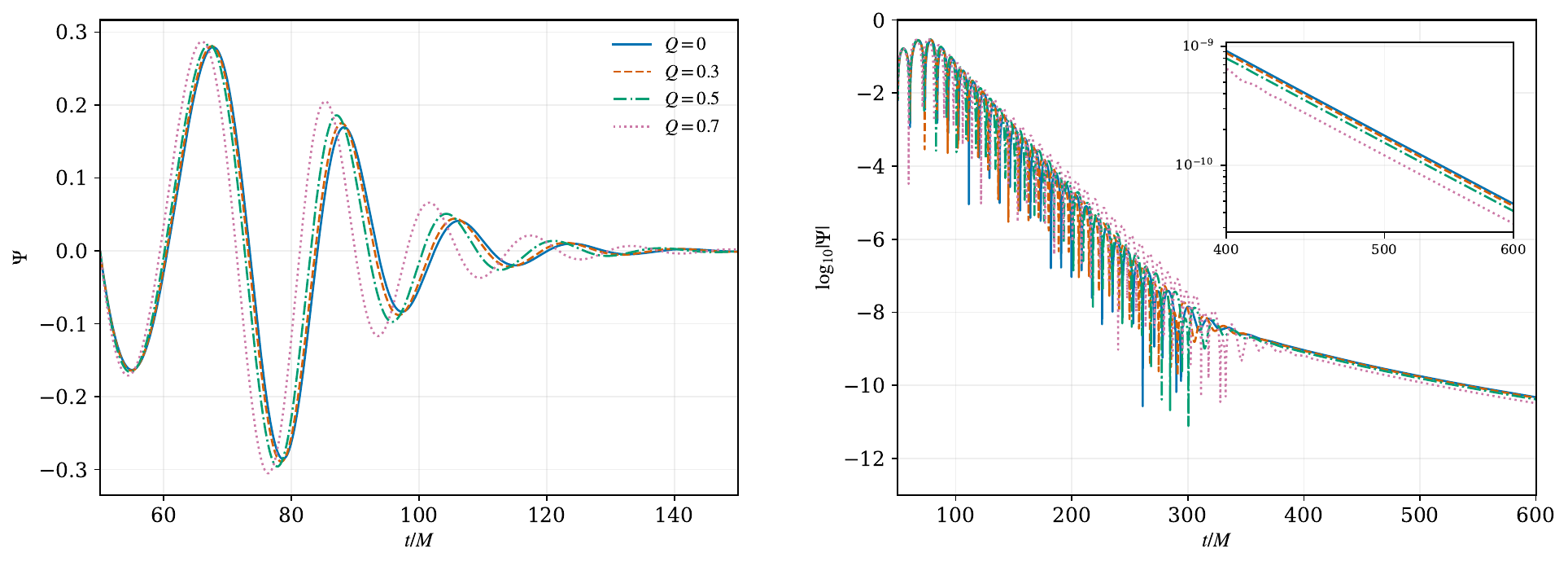}
\caption{Axial time-domain response for $Q/M=0,0.3,0.5,0.7$, with $M=1$, $\ell=2$, $\beta=0.2$, $\gamma=M$, and $\eta=200M^2$. The left panel shows $\Psi(t)$, while the right panel shows $\log_{10}|\Psi(t)|$, with an inset displaying the late-time amplitude. }
\label{fig:time-domain-Q}
\end{figure*}

\begin{figure*}[t]
\centering
\includegraphics[width=0.98\textwidth]{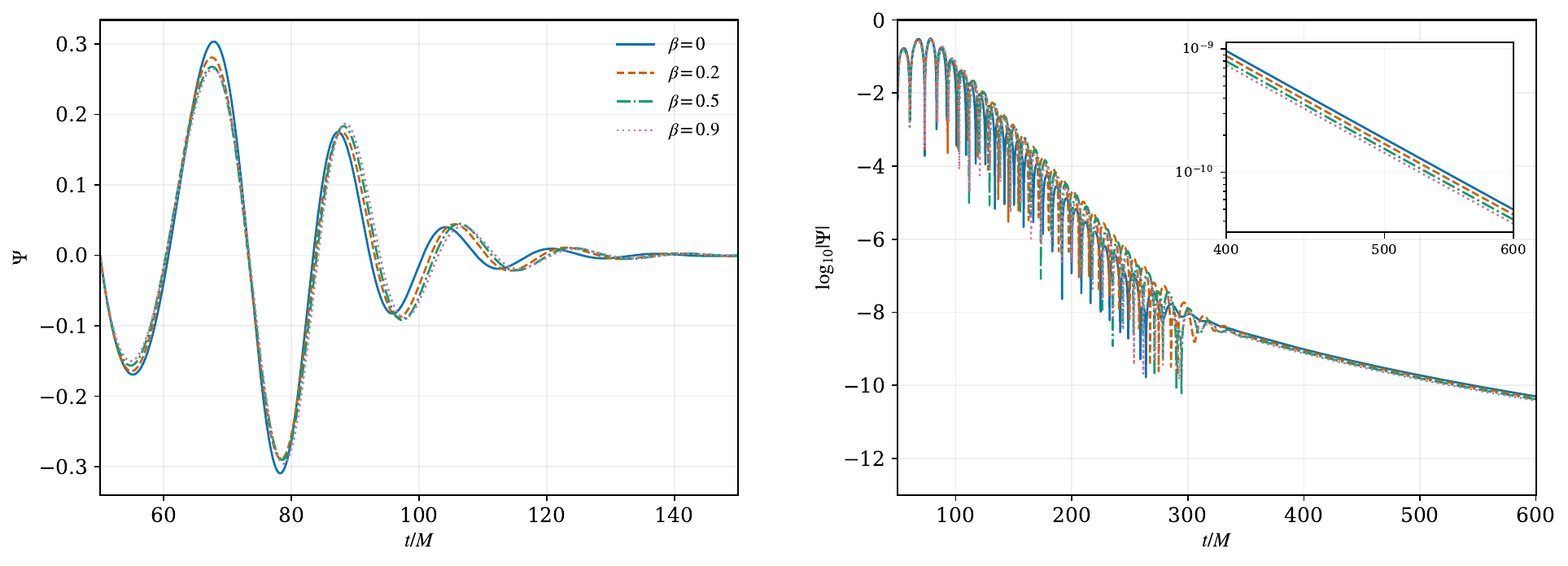}
\caption{Axial time-domain response for $\beta=0,0.2,0.5,0.9$, with $Q=0.3M$, $\ell=2$, $\gamma=M$, and $\eta=200M^2$. The left panel shows $\Psi(t)$, while the right panel shows $\log_{10}|\Psi(t)|$, with a late-time amplitude inset. The $\beta=0$ curve is the Bardeen reference.}
\label{fig:time-domain-beta}
\end{figure*}

\begin{figure*}[t]
\centering
\includegraphics[width=0.98\textwidth]{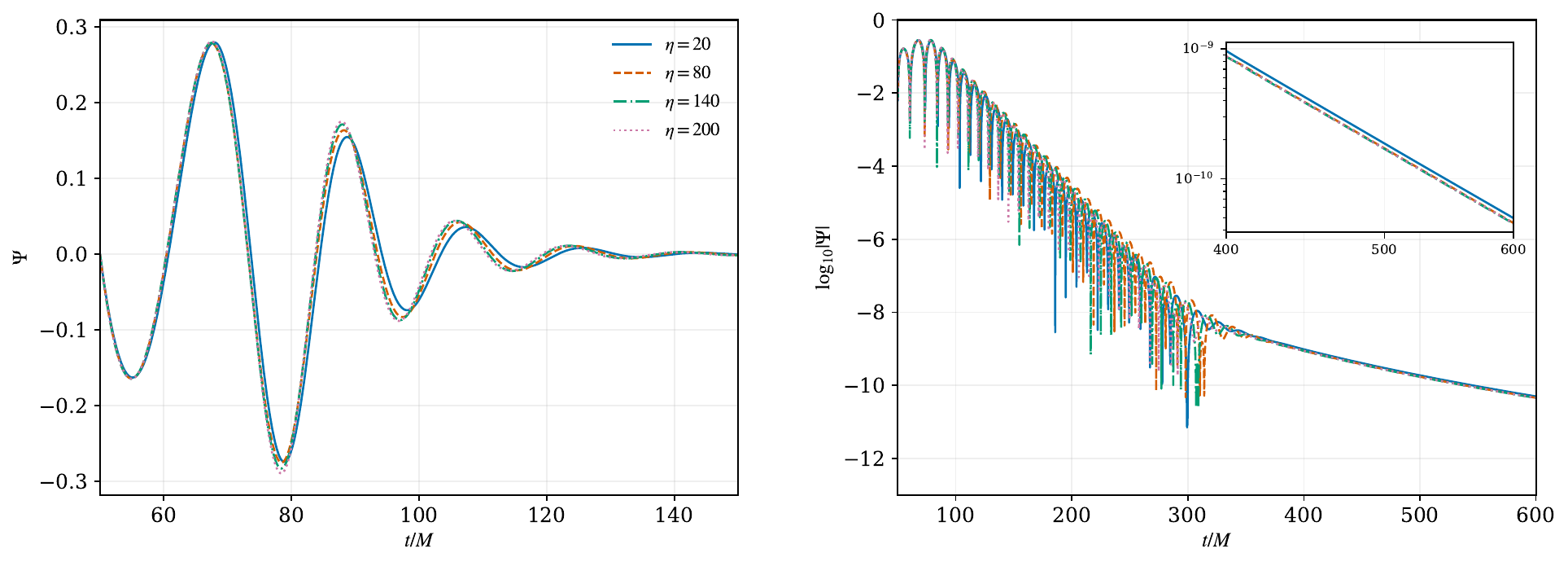}
\caption{Axial time-domain response for $\eta/M^2=20,80,140,200$, with $Q=0.3M$, $\ell=2$, $\beta=0.2$, and $\gamma=M$. The left panel shows $\Psi(t)$, while the right panel shows $\log_{10}|\Psi(t)|$ over a longer time interval.}
\label{fig:time-domain-eta}
\end{figure*}

\begin{figure*}[t]
\centering
\includegraphics[width=0.98\textwidth]{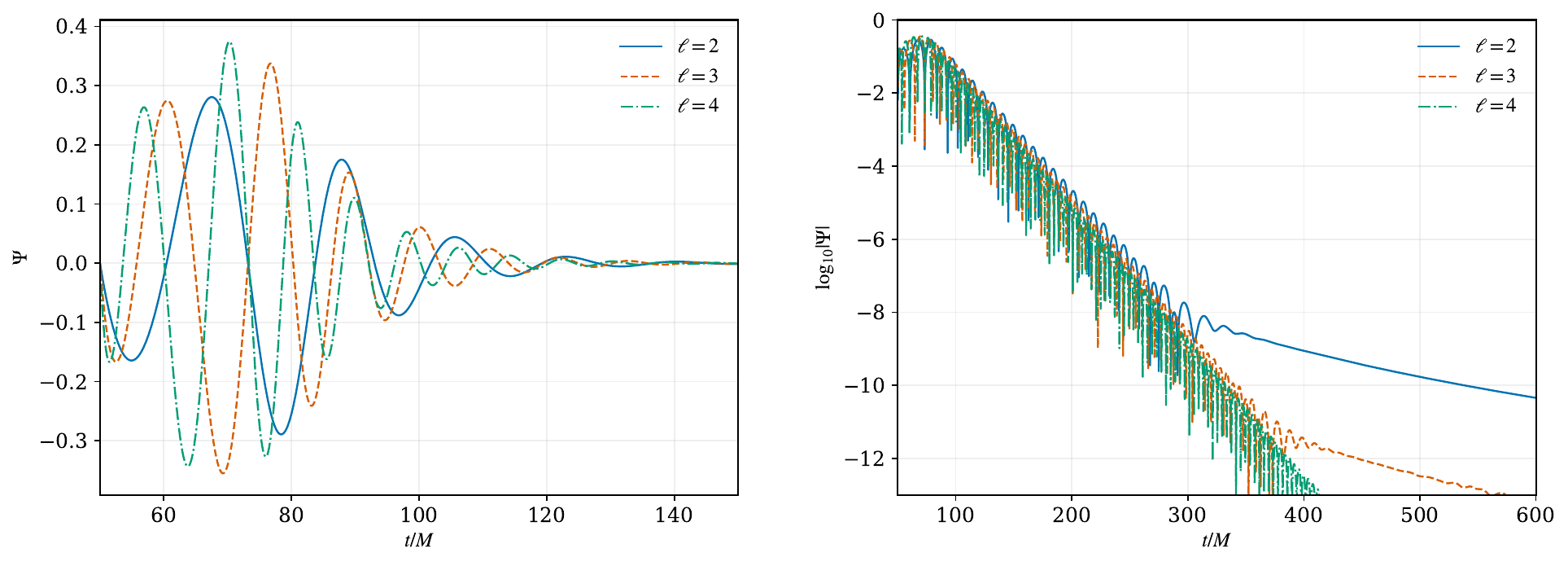}
\caption{Axial time-domain response for $\ell=2,3,4$, with $Q=0.3M$, $\beta=0.2$, $\gamma=M$, and $\eta=200M^2$.  The left panel shows the waveforms $\Psi(t)$, while the right panel shows $\log_{10}|\Psi(t)|$. This figure shows that higher multipoles oscillate more rapidly during the ringing stage.}
\label{fig:time-domain-ell}
\end{figure*}

Figures~\ref{fig:time-domain-Q}--\ref{fig:time-domain-ell} present the time-domain response of axial perturbations. All configurations use the same Gaussian initial pulse and the same extraction convention. The signals exhibit damped ringing, followed by a late-time tail. Figure~\ref{fig:time-domain-Q} shows that increasing $Q$ produces faster oscillations and a more slowly decaying ringing envelope. These trends agree with the increase in $\omega_R$ and the decrease in $|\omega_I|$ in Table~\ref{tab:qnm-Q}. The phase differences accumulate during the evolution. In contrast to the ringing behavior, the late-time inset shows a smaller tail amplitude for larger $Q$ over the displayed interval. A weaker tail does not imply faster QNM damping, since the tail and ringing are distinct contributions to the response. 

Figure~\ref{fig:time-domain-beta} illustrates the effect of the hair parameter $\beta$. Compared with the hair-free case, the sampled configurations with nonzero $\beta$ have lower oscillation frequencies and smaller damping rates, as found in Table~\ref{tab:qnm-beta}. However, the dependence on $\beta$ is not monotonic, so increasing the hair parameter does not always prolong the ringing. The late-time curves have similar shapes, with smaller amplitudes at larger $\beta$ over the displayed interval. Thus, the hair parameter $\beta$ affects the oscillation frequency and damping rate during the ringing stage, as well as the amplitude of the late-time tail. 

Figure~\ref{fig:time-domain-eta} shows increasing oscillation frequencies as $\eta$ increases, consistent with Table~\ref{tab:qnm-eta}. The damping varies nonmonotonically; among the displayed values, $\eta/M^2=80$ has the smallest damping rate in the frequency-domain calculation. The late-time curves lie close to one another, with only small amplitude differences visible in the inset. For this parameter range, changes in $\eta$ are more apparent during ringing than in the late-time tail. 

Figure~\ref{fig:time-domain-ell} compares the waveforms for $\ell=2,3,4$. Larger $\ell$ produces more rapid oscillations, consistent with the increase in the real part of the quasinormal frequency reported above. The slowly decaying tail is most clearly visible for $\ell=2$ in the right panel of Fig.~\ref{fig:time-domain-ell}.

\section{Discussion}
\label{sec:discussion}
An extended exterior source links the orbital, optical, and axial results. At the multiband benchmark, its characteristic radius is $x_h=2.43850$, and approximately $84\%$ of the added hair mass lies outside the outer horizon. The resulting radial profile supplies an additional restoring region for timelike motion while maintaining a capture size inside the selected Sgr~A* intervals. The three physical marginal-stability radii therefore describe a connected sequence of stable and unstable regions: the outer root is the first loss of circular stability along the branch connected to infinity, and the two inner roots bound the additional stable family.

The three equal-$(q,e)$ trajectories sharpen this geometric interpretation. Their common frequency ratio coexists with different absolute radial frequencies, energies, and angular momenta. Their distinct harmonic spectra show how a branch label completes the periodic-orbit taxonomy. The eikonal calculation supplies a complementary connection: the global capture maximum determines the leading axial oscillation scale and its radial curvature determines the leading damping. Finite multipoles retain additional sensitivity to the effective source through the remaining terms in $V_{\rm ax}$.

The exact transformation $(\beta,\gamma)\mapsto(c\beta,\gamma/c)$ preserves all sectors studied here. In the screened exterior, the leading combination $A=(1-s)g^2$ further organizes their geometric sensitivity. An extended distribution separates the radii sampled by different observables and exposes structure beyond that approximation. For example, changing $\eh$ from $1$ to $29$ at fixed $g=0.45$, $s=0.25$ changes the selected outer-orbit radial period by about $0.186\%$ and the shadow radius by about $11.48\%$. The effective source obeys the weak energy condition; the multiband benchmark violates the dominant energy condition over part of the exterior. This source behavior helps specify the matter properties associated with the additional stable band.

The interpretation follows a defined hierarchy of dynamical descriptions. Neutral test bodies follow exact conservative geodesics of the background, and their radiation is represented by the complete leading mass quadrupole evaluated in asymptotically normalized coordinate time \cite{BabakEtAl2007}. The axial spectrum belongs to an effective anisotropic source with $\delta u_A=\delta n_A=0$, $\delta T_{iA}=p_t h_{iA}$, and $\delta T_{AB}^{\mathrm{odd}}=0$, retaining the stress response induced by the perturbed metric. A microscopic matter completion supplies the additional perturbation degrees of freedom and their coupling to this sector. The optical calculation assigns the observed photons to an independent minimally coupled Maxwell field; calibrated EHT intervals then define conditional shadow-size consistency sets, with the alternative Sgr~A* mass-to-distance priors treated separately \cite{EHTSgrAVI2022,StuchlikSchee2019}. The QNM tables preserve their $M=1$ scan convention, while the orbital and optical comparisons fix $\mathcal M$; explicit conversions connect the two parameterizations. Within this framework, orbital stability, axial damping, and null capture probe distinct properties of the same exterior profile. Radiation reaction and self-force evolution determine how an inspiral explores the available orbital branches \cite{BarackPound2019}, while a complete observational analysis can incorporate the associated emission model, detector response, and parameter likelihood. This hierarchy identifies the physical content of the present calculations and a systematic path to their extension.

\section{Conclusions}
\label{sec:conclusions}

We have studied conservative periodic geodesics, quadrupole gravitational waveforms, capture shadows, and axial quasinormal modes in the nonsingular hairy Bardeen spacetime. A common interpretation emerges from the exterior mass profile: the additional anisotropic source changes the radial restoring force, the photon capture potential, and the effective axial wave barrier. The ADM mass $\mathcal M=M+\beta\gamma/2$ separates the overall scale from these changes in the dimensionless geometry.

The strongest orbital effect is a bifurcation of the stable circular sequence. At $(g,s,\hat\eta)=(0.45,0.25,29)$, the marginal-stability radii are $x=3.02988$, $3.50549$, and $5.74669$. A bound inner stable band lies between the first two radii, and the outer stable sequence extends from the third to infinity. Three periodic geodesics in this geometry share $(q,e)=(6,0.05)$, with radial periods approximately $294.06275\mathcal M$, $303.70976\mathcal M$, and $629.50150\mathcal M$. Their separate energies, angular momenta, and absolute frequencies establish the role of an additional branch index in identifying a periodic trajectory. Independent proper-time evolution and high-precision quadrature confirm the three solutions.

The coordinate-time quadrupole spectra give a direct representation of this branch information. Their line locations and amplitudes retain the different orbital periods even when the winding ratio and eccentricity coincide. Inversion symmetry of the mass quadrupole also fixes the generic eccentric-waveform period to $T_h=zT_r/\gcd(z,2)$: even-leaf orbits repeat after half their spatial closure time. This symmetry provides a useful spectral check and identifies the appropriate interval for Fourier-series normalization.

The same multiband geometry has shadow deviation $\delta=-0.13818$ in the independent-Maxwell prescription. It lies within both selected calibrated Sgr~A* intervals. On the slice $g=0.45$, $s=0.25$, the interval $27.86087<\hat\eta<29.34590$ combines disconnected stable bands with consistency under both adopted mass-to-distance priors. The two scalar shadow intervals remain separate conditional tests. Their overlap demonstrates that the chosen optical criterion admits a substantially richer circular-orbit structure than the Schwarzschild sequence.

The axial calculation adds the response of the effective source to this geometric picture. Within the adopted closure, positivity of the axial potential establishes mode stability for $\ell\geq2$ throughout the positive-parameter black-hole domain. In the sampled $M=1$ charge scan, increasing $Q$ raises the oscillation frequency and lowers the damping rate for $\ell=2,3,4$. The hair scans exhibit competing effects: the damping time has a maximum within the sampled $\beta$ range, while the $\ell=2$ real frequency develops a shallow minimum. Along the sampled $\eta$ scan, the real frequency increases and the longest tabulated damping time occurs at $\eta=80M^2$. The seed-mass frequencies convert to ADM units through $\mathcal M\omega=(\mathcal M/M)(M\omega)$; the $\beta$ scan therefore traces a changing ADM mass alongside a changing source distribution. The large-multipole spectrum independently approaches the photon-sphere prediction: at $\ell=40$, the scaled real and imaginary parts agree with their leading eikonal values to $0.08\%$ and $0.03\%$, respectively.

Two parameter combinations organize the interpretation across sectors. The exact product $\beta\gamma$ fixes an invariance shared by the metric, geodesics, Maxwell capture problem, and adopted axial operator. In the screened exterior, $A=(1-s)g^2$ controls the leading orbital and optical departures from Schwarzschild. An extended distribution introduces additional radial structure and separates their responses. The present results provide a basis for following how that structure affects a small body as dissipation changes its orbit and how a microscopic matter model modifies the perturbation spectrum. Coupled matter perturbations, self-force evolution, and emission modeling with a consistent photon sector offer concrete routes from these conservative and linear-response results to astrophysical applications.

\begin{acknowledgments}
This research was funded by the Guizhou Provincial Basic Research Program General Project (No.~MS [2026] 068), the Guizhou Provincial Basic Research Program (Natural Science) Youth Guidance Program  (No.~QN [2025] 365), the National Natural Science Foundation of China (No.~12505064), the project of Young Scientific and Technical Talents Development of Education Department of Guizhou Province (No.~[2024] 79), and the Guizhou Provincial Basic Research Program (Natural Science) under Grant No.~QN [2025] 310. A. \"O. acknowledges networking support from COST Actions CA21106 (CosmicWISPers), CA22113 (THEORY-CHALLENGES), CA21136 (CosmoVerse), CA23130 (BridgeQG), CA23115 (RQI), CA24139 (SCALES), CA24153 for(EPIGRAPHY),CA24101 (FuSe) and CA24149 (EXPAND) funded by COST (European Cooperation in Science and Technology).  A. \"O. thanks Eastern Mediterranean University, TUBITAK, and ULAKBIM. A. \"O. also thanks EMU, TUBITAK, ULAKBIM (Turkiye) and SCOAP3 (Switzerland) for their support.
\end{acknowledgments}

\appendix

\section{Numerical implementation and validation}\label{app:validation}
\label{sec:validation}
The calculation uses analytic first and second derivatives of the lapse, bracketed root searches, Gaussian quadrature in the radial anomaly, and uniform coordinate-time sampling. 

First, symbolic differentiation verifies $F'$ and $F''$, the effective stress tensor, its radial conservation identity, and the coefficients in Eqs.~\eqref{eq:core} and \eqref{eq:expansions}. Numerical evaluation of the symbolic expressions agrees with the independently coded derivatives with maximum scaled residual $1.4\times10^{-14}$ at the tested radii. The known Schwarzschild radii agree with $2,3,4,6$ within $3\times10^{-14}$.

Second, Schwarzschild eccentric orbits reproduce the independent Darwin integrals. For the tested $(p,e)$ values, the discrepancies are below $2.4\times10^{-12}$ in $\Delta\phi$ and $5.4\times10^{-11}$ in $T_r$. The implemented quadrupole reproduces the circular analytic polarization normalization within $3\times10^{-16}$.

Third, a DOP853 integration of the proper-time geodesic equations, performed independently of the anomaly interpolation, checks energy conservation, radial closure, coordinate time, and azimuth. For the three equal-label orbits, the maximum energy residual is below $6\times10^{-16}$ and the azimuthal discrepancy below $1.6\times10^{-11}$. The more demanding $q=15/4,e=0.5$ example over four radial cycles has an energy residual below $1.3\times10^{-14}$ and closure phase error below $1.4\times10^{-10}$.

Fourth, an independent 65-digit calculation differentiates the original lapse and evaluates a different, cosine-radius quadrature. It reproduces all three marginal stability radii and all three $q=6$ solutions. This check is valuable because the small-eccentricity inner family requires accurate turning-point differences. Refining the high-precision quadrature from 64 to 128 nodes changes the three $q$ values by less than $5\times10^{-47}$. The independent quadrature controls cancellation errors in the small-eccentricity inner family.

Finally, the production quadratures are compared at 128, 256, 512, and 1024 points. Doubling time and anomaly resolution from approximately $16384$ to $32768$ changes the first 256 complex polarization harmonics by a relative $L^2$ norm below $10^{-12}$ in the validation set. The even-leaf period identity is checked directly. Root scans enforce an exterior horizon and a radially allowed interval. The quoted tolerances apply to the displayed benchmark families; additional resolution is used as a turning point approaches a separatrix.

For the axial calculation, symbolic elimination of $H_0,H_1$ reproduces the master potential. Independent forms of that potential agree to $5.6\times10^{-17}$ on the test grid. The spectral audit verifies all 84 tabulated value entries to their quoted precision, while time-grid refinement gives second-order convergence and independent ringdown fits agree with the frequency-domain results as reported in Sec.~\ref{sec:qnm_results}.

\section{Exact radial derivatives and curvature identities}
\label{app:derivatives}
For $u=x^3/(2s\eh)$ and $B=x^2+g^2$, the derivatives used throughout are
\begin{align}
F'={}&\frac{2(1-s)x(x^2-2g^2)}{B^{5/2}}
+\frac{2s}{x^2}\left[1-(1+3u)e^{-u}\right],\\
F''={}&\frac{2(1-s)(-2x^4+11g^2x^2-2g^4)}{B^{7/2}}
\nonumber\\
&+\frac{2s}{x^3}\left[-2+(2+9u^2)e^{-u}\right].
\label{eq:Fderivs}
\end{align}
The $s=0$ expression is evaluated by taking the hairless branch directly. The numerical implementation uses $\operatorname{expm1}(-u)$ to evaluate $e^{-u}-1$ without cancellation when $u$ is small. For the metric \eqref{eq:metric},
\begin{align}
\MM^2 R&=-F''-\frac{4F'}x+\frac{2(1-F)}{x^2},\\
\MM^4 K&=F''{}^2+\frac{4F'^2}{x^2}+\frac{4(1-F)^2}{x^4}.
\end{align}
These expressions yield the central limits in Eq.~\eqref{eq:invariants} and the Schwarzschild value $K=48/(\MM^4x^6)$.

\section{Turning-point and separatrix control}
\label{app:numerics}
For a simple turning-point pair, the anomaly integrand has finite limits
\begin{align}
\left.\frac{\dd\tau}{\dd\chi}\right|_{\chi=0}
&=\sqrt{\frac{2pe}{(1+e)^2\mathcal R'(x_p)}},\\
\left.\frac{\dd\tau}{\dd\chi}\right|_{\chi=\pi}
&=\sqrt{\frac{2pe}{(1-e)^2[-\mathcal R'(x_a)]}}.
\end{align}
The required signs are $\mathcal R'(x_p)>0$ and $\mathcal R'(x_a)<0$. Near either endpoint, direct subtraction $E^2-V_{\mathcal{L}}(x)$ loses precision. Instead we evaluate
\begin{equation}
\mathcal R(x)=-\int_{x_{
\rm end}}^x V_{\mathcal{L}}'(y)\dd y
\end{equation}
with a local four-point Gauss rule, using half-angle expressions for $x-x_p$ and $x_a-x$. Away from the endpoints, direct evaluation is well conditioned. The root search is refined with a higher-order quadrature before an orbit is accepted.

At an unstable circular separatrix, write $V_{\mathcal{L}}\simeq V_u-\kappa^2(x-x_u)^2/2$ with $\kappa^2=|V_{\mathcal{L}}''(x_u)|$. If the energy deficit vanishes linearly in a control parameter $\epsilon$, the logarithmic part of the winding ratio is
\begin{equation}
q=\frac{\mathcal{L}}{\sqrt2\pi\kappa x_u^2}
\ln\frac1\epsilon+O(1).
\label{eq:log}
\end{equation}
A dimensional control parameter requires a fixed reference scale inside the logarithm, absorbed into the $O(1)$ term. The coordinate-time Lyapunov exponent is $\lambda_t=(F_u/E)\kappa/\sqrt2$. The logarithmic divergence requires increased resolution near a separatrix. Convergence is established through quadrature refinement and independent proper-time integration.

\section{Circular waveform normalization}
For an exactly circular orbit at radius $x_0$, choose the observer azimuth as zero and write $\phi=\Omega t$. Equations~\eqref{eq:hplus} and \eqref{eq:hcross} reduce, up to the polarization-basis sign convention, to
\begin{align}
h_+&=-\frac{2\mu x_0^2\Omega^2}{D}(1+\cos^2\iota)\cos(2\phi),\\
h_\times&=-\frac{4\mu x_0^2\Omega^2}{D}\cos\iota\sin(2\phi).
\end{align}
The numerical implementation reproduces these coefficients and the polarization normalization to floating-point precision.

\bibliography{reference}

\end{document}